\documentclass[11pt]{article}
\usepackage[T1]{fontenc}
\usepackage[utf8]{inputenc}
\usepackage{lmodern}
\usepackage[margin=1in]{geometry}
\usepackage{amsmath,amssymb,amsthm,mathtools,bm}
\usepackage[authoryear,round]{natbib}
\usepackage{booktabs,array,threeparttable}
\usepackage{enumitem}
\usepackage{microtype}
\usepackage{xcolor}
\usepackage{tikz}
\usetikzlibrary{arrows.meta,positioning}
\usepackage{algorithm}
\usepackage{algpseudocode}
\usepackage{caption}
\usepackage[colorlinks=true,linkcolor=blue!50!black,citecolor=blue!50!black,urlcolor=blue!50!black]{hyperref}

\newtheorem{theorem}{Theorem}
\newtheorem{proposition}{Proposition}
\newtheorem{lemma}{Lemma}
\newtheorem{corollary}{Corollary}
\theoremstyle{definition}
\newtheorem{definition}{Definition}
\newtheorem{assumption}{Assumption}

\newtheorem{example}{Example}
\theoremstyle{remark}
\newtheorem{remark}{Remark}

\newcommand{\indep}{\mathrel{\perp\!\!\!\perp}}
\newcommand{\nindep}{\mathrel{\not\!\perp\!\!\!\perp}}
\newcommand{\MB}{\mathrm{MB}}
\newcommand{\PA}{\mathrm{PA}}
\newcommand{\CH}{\mathrm{CH}}
\newcommand{\SP}{\mathrm{SP}}
\newcommand{\PC}{\mathrm{PC}}
\newcommand{\nb}{\mathrm{ne}}
\newcommand{\V}{\mathcal V}
\newcommand{\W}{\mathcal W}
\newcommand{\T}{\mathcal T}
\newcommand{\E}{\mathrm{E}}
\newcommand{\Var}{\mathrm{Var}}
\newcommand{\dsep}{\perp_{G}}

\title{Variable selection with regular vine copulas:\\ Markov blanket recovery by voting over structures}
\author{
Daniel Garzón Rodríguez\thanks{Corresponding author: \texttt{dagarzonro@unal.edu.co}.}\\
\small Universidad de La Sabana\\
\small Department of Statistics, Universidad Nacional de Colombia, Bogotá, Colombia
\and
Mario E. Arrieta-Prieto\\
\small Assistant Professor, Department of Statistics\\
\small Universidad Nacional de Colombia, Bogotá, Colombia
}
\date{December 2026}

\begin{document}
\maketitle

\begin{abstract}
We study variable selection through recovery of the Markov blanket of a response $Y$ from regular
vine copulas fitted to $(Y,X_1,\dots,X_p)$. Each pair $\{Y,X_j\}$ is the conditioned set of exactly
one edge of a regular vine, and $X_j$ is a \emph{neighbour} of $Y$ when that edge does not carry the
independence copula. Under the simplifying assumption and faithfulness to a directed acyclic graph,
$X_j$ is a neighbour if and only if the conditioning set of its edge with $Y$ does not d-separate
them. Parents and children of $Y$ are therefore neighbours in every vine, whereas a spouse is a
neighbour only when the conditioning set leaves an active path to $Y$. Faithfulness to an undirected
graph fails whenever the graph has a v-structure. The procedure fits many vine structures, prunes
the neighbours of $Y$ in each using conditional independence tests, and retains covariates selected
in at least a fraction $c$ of the structures. Assuming consistent tests, we characterise the
large-sample limit of this vote. It recovers the blanket only for thresholds below the frequency
with which spouses are reached, and such a threshold need not exist. We also give finite-sample
bounds. The implementation uses nonparametric pair copulas and a mutual-information test with a
distribution-free null. In simulations validated on new seeds with rules fixed in advance, voting
with $c=0.25$ outperformed nonparametric D-vine regression (Kraus and Czado, 2017), implemented
with our kernel estimator, in all four designs where most or all blankets contain descendants of
$Y$, raising the mean $F_1$ by $0.06$ to $0.15$. In the parents-only design, the difference was not
significant. The vote also outperformed all eight Markov blanket algorithm--test combinations in
the parents-only design, and IAMB and Grow--Shrink in a children-and-spouses design, except
Grow--Shrink with our nonparametric test.

\medskip
\noindent\textbf{Keywords:} conditional independence; d-separation; Markov blanket;
nonparametric copula; simplifying assumption; variable selection; vine copula.
\end{abstract}

\section{Introduction}\label{sec:intro}

Let $Y$ be a response and $X=(X_1,\dots,X_p)$ a vector of covariates. A Markov blanket of $Y$ is
a set $M\subseteq\{1,\dots,p\}$ such that $Y\indep X_{M^c}\mid X_M$, and the Markov boundary
$\MB(Y)$ is the smallest such set. Under positivity the boundary is unique
\citep{pearl1988}. It is the natural target of variable selection when the aim is to find the
variables that carry all the information about $Y$, rather than a good predictor. If the joint
distribution is faithful to a directed acyclic graph (DAG), $\MB(Y)$ consists of the parents of
$Y$, its children, and the other parents of its children (the \emph{spouses}). Following common
usage, we also call $\MB(Y)$ the Markov blanket, or simply the blanket. Constraint-based
algorithms such as Grow--Shrink \citep{margaritis1999}, IAMB \citep{tsamardinos2003} and the
HITON family \citep{aliferis2010} recover it with sequences of conditional independence tests.
Under a Gaussian copula, Grow--Shrink can be run with rank correlations \citep{musella2019}.

Vine copulas \citep{bedford2001,bedford2002,aas2009} offer a different route. A regular vine on
the $d=p+1$ variables $(Y,X)$ is a nested sequence of trees whose edges carry bivariate (pair)
copulas, each describing the dependence of two variables given a conditioning set. Every
unordered pair of variables is the conditioned set of exactly one edge. Once a vine has been
fitted, each covariate $X_j$ therefore has a single edge with $Y$, with some conditioning set $D_j$,
and we call $X_j$ a neighbour of $Y$ when that edge does not carry the independence copula. In
the vine literature, variable selection is usually done with D-vine regression, which places $Y$
at one end of a D-vine and adds covariates greedily as long as the conditional log-likelihood
improves enough \citep{kraus2017}. Nonparametric and high-dimensional versions are available
\citep{tepegjozova2022,sahin2024}.

Different vine structures give different neighbour sets, but the differences follow a pattern.
Under the simplifying assumption and faithfulness to a DAG, $X_j$ is a neighbour of $Y$ in a vine if
and only if the conditioning set of their edge does not d-separate them (Theorem~\ref{thm:dsep}).
Parents and children are never d-separated from $Y$, so they are neighbours in every vine. A spouse
is a neighbour only if the conditioning set of its edge leaves an active path to $Y$, which happens,
for example, when it contains a common child. Every other variable fails to be a neighbour in at least one vine (Proposition~\ref{prop:intersection}), although it may be a neighbour in others. Once the whole blanket is among the candidates, pruning with conditional
independence tests removes the remaining variables (Theorem~\ref{thm:pruning}). The blanket is thus
the part of the neighbour set that is stable across structures, which motivates fitting many
structures, pruning in each, and voting.

\paragraph{Contributions.}
\begin{enumerate}[leftmargin=*,itemsep=2pt]
\item We characterise the neighbours of $Y$ in an arbitrary regular vine through d-separation
      (Theorem~\ref{thm:dsep}). It follows that the parent--child set is contained in the
      neighbours of every vine and equals the intersection of the neighbour sets over all vines
      (Proposition~\ref{prop:intersection}). Spouses belong to the union of these sets.
\item We show that faithfulness to an \emph{undirected} graph, which would make the whole Markov
      blanket appear in every vine, is incompatible with any v-structure
      (Proposition~\ref{prop:undirected}). In particular it fails whenever $Y$ has two non-adjacent
      parents, so it cannot justify vine-based selection in most models of interest.
\item We prove that pruning needs neither faithfulness nor the simplifying assumption
      (Theorem~\ref{thm:pruning}), and describe what pruning returns when the candidate set misses
      a spouse (Lemma~\ref{lem:output}).
\item Assuming consistent tests, we characterise the large-sample limit of voting over structures
      (Theorem~\ref{thm:vote}). Parents and children are always selected, a spouse is selected if
      and only if at least a fraction $c$ of the structures reach it, and variables outside the
      blanket can only enter through structures that miss a spouse. We also give finite-sample
      bounds that hold for any distribution of independently drawn structures
      (Theorem~\ref{thm:finite}).
\item We describe a nonparametric implementation based on kernel pair-copula estimators and a
      mutual-information test with a distribution-free null, and report simulation studies against
      nonparametric D-vine regression and classical Markov blanket algorithms, each validated on new
      seeds with a rule fixed before running.
\end{enumerate}

\paragraph{Summary of the simulations.} When the blanket contains children and spouses of $Y$,
voting achieved a higher mean $F_1$ score than our implementation of nonparametric D-vine regression
in two low-dimensional and two high-dimensional designs, with differences between $+0.060$ and
$+0.147$. In these designs the forward search of D-vine regression tended to leave out parents once
the children were in the model. When the blanket consisted only of parents, the difference between
the two methods was not significant in one design, and D-vine regression was better in the
parents-only subset of another. All competing methods were implemented by us
(Section~\ref{sec:discussion}).

\subsection{Related work}\label{sec:related}

\paragraph{Vine-based variable selection and structure ensembles.}
D-vine regression \citep{kraus2017} fixes a D-vine with $Y$ at one end and orders the covariates by
forward selection. \citet{tepegjozova2022} extend this approach to C-vines, nonparametric pair
copulas and a two-step-ahead search, while \citet{sahin2024} develop sparse high-dimensional
vine-based quantile regression. In their high-dimensional application, \citet{tepegjozova2022}
repeat the selection over 100 random training/evaluation splits and use the resulting frequencies
to order the covariates. These frequencies describe positions in the selected order; they do not
measure how consistently a covariate belongs to the Markov boundary of a specified response.

Vine copulas have also been used to generate knockoffs for variable selection with false discovery
rate control \citep{kurz2022,romanvasquez2025}. \citet{marquezurbina2026} extend this approach to
mixed clinical and genetic data using truncated latent D-vine and latent C-vine knockoff
constructions. In these methods, the vine models the joint distribution of the covariates and
their knockoff copies, and selection is carried out through the knockoff framework.
\citet{sahinjoe2025} use mutual-information filtering and forward selection for vine-based
classification. For electronic health records, \citet{samad2026} use the tree structure of a
fitted vine to rank variables by their conditional-dependence positions and identify central
variables. \citet{holmsen2026} use simplified D-vines to construct a nonparametric mutual-information
estimator by factorising the density ratio into pair-copula contributions. This estimator is
relevant to the dependence measures used in vine-based procedures, although variable selection is
not its objective.

Several papers also consider how to construct or combine multiple vine structures.
\citet{vatter2025} use random search, held-out predictive scores and model confidence sets to
construct ensembles for density estimation and regression. \citet{pfeifer2026} propose Trunc-Opt,
which uses an information-theoretic score and conditional-independence information to construct
truncated vines. Our use of multiple structures has a different purpose. We do not select or
average vines according to their fit; the structures provide different conditioning sets for the
edges involving $Y$. This variation matters because whether a spouse of $Y$ is a neighbour depends
on the conditioning set associated with its edge, as shown in Section~\ref{sec:theory}.

\paragraph{Markov-blanket discovery.}
Constraint-based algorithms such as Grow--Shrink, IAMB and the HITON family recover Markov
blankets through sequences of conditional-independence tests
\citep{margaritis1999,tsamardinos2003,aliferis2010}. Several more recent methods address the
sensitivity of these procedures to finite-sample testing errors or to violations of faithfulness.
\citet{hassan2025} propose PPFS, a wrapper method that obtains Markov blankets over several data
folds and uses the frequency of their members to select a blanket. \citet{lee2026} introduce kOMB,
which relaxes the faithfulness assumption to accommodate higher-order dependencies, including XOR
and parity relationships. \citet{chen2026csmb} propose CSMB, a constrain--select procedure that
restricts candidate parent--child and spouse sets, confirms membership within these sets, and then
refines the removal decisions using local and global evidence. These methods address different
sources of difficulty in Markov-blanket discovery. In particular, kOMB considers settings that are
outside the faithfulness assumption used in our theoretical characterisation.

Selection frequencies also appear in related methods, although the objects being repeated differ.
Stability selection \citep{meinshausen2010} retains variables selected in a large fraction of
subsamples. \citet{colombo2014} study the sensitivity of the PC algorithm to variable ordering in
high-dimensional settings. PPFS aggregates blankets obtained from different data folds, whereas
our procedure changes the vine structure and counts how often each covariate remains after
conditional-independence pruning. The distinction is important: the frequency in our procedure
reflects how often a structure provides a conditioning set under which a variable remains a
neighbour of $Y$. Section~\ref{sec:vote} studies the consequences of thresholding these frequencies.

\paragraph{Conditional-independence testing.}
\citet{bauer2016} construct Bayesian networks from pair-copula constructions and use a vine-based
conditional-independence test within the PC algorithm. In our setting, the pruning step transforms
$Y$ and $X_j$ using their conditional distribution functions given the other candidates, and then
tests whether the transformed variables are independent. This is related to the partial-copula
approach to conditional-independence testing \citep{bergsma2011,petersen2021}. Independence of the
ordinary partial copula does not, in general, imply conditional independence without additional
assumptions. \citet{bianchi2023} develop a weighted partial-copula test based on a
Cram\'er--von Mises statistic, with bootstrap calibration using estimated conditional marginal
distributions.

\citet{bortolato2026} propose copula e-values for conditional-independence testing based on the
copula density of conditional probability integral transforms. One of their constructions allows
the expansion coefficients to depend on the conditioning variables; they then combine edge-level
e-values to control error rates in causal-skeleton recovery under specified separating-set
conditions. Their inferential target is the causal skeleton. Here, the conditional transforms are
obtained through vine $h$-function recursions and a mutual-information test is used to prune the
candidate neighbours of a specified response. For a broader overview, \citet{averin2026} review
partial-correlation, contingency-table, regression, nearest-neighbour, kernel and
machine-learning-based conditional-independence tests. They also discuss how conditioning-set size
and finite-sample testing errors affect constraint-based causal discovery.

\paragraph{The simplifying assumption.}
The population characterisation of vine neighbours relies on the simplifying assumption: pair
copulas must not depend on the values of their conditioning variables. Without this assumption,
stepwise estimators of simplified vines converge to the partial vine copula
\citep{spanhel2019}. From the second tree on, an edge can indicate independence without conditional
independence \citep{petersen2021}; from the third tree on, it can also indicate dependence when
conditional independence holds \citep{spanhel2019}. We return to this issue in
Remark~\ref{rem:s2} and Section~\ref{sec:discussion}.

\paragraph{Outline.}
Section~\ref{sec:background} fixes notation. Section~\ref{sec:theory} relates vine neighbours to
the Markov blanket, Section~\ref{sec:pruning} studies pruning and Section~\ref{sec:vote} the vote.
Section~\ref{sec:method} describes the nonparametric implementation, Section~\ref{sec:sim} the
simulation studies, and Section~\ref{sec:discussion} the limitations. Appendix~\ref{app:tech}
collects technical remarks on the implementation.

\section{Background and notation}\label{sec:background}

\subsection{Markov blankets and graphs}

We write $[p]=\{1,\dots,p\}$, use $Y$ also as the label of the response, and identify a set
$A\subseteq[p]$ with the vector $X_A$. A set $M\subseteq[p]$ is a Markov blanket of $Y$ if
$Y\indep X_{[p]\setminus M}\mid X_M$. We use the four graphoid properties of conditional
independence: \emph{decomposition} ($Y\indep(A,B)\mid C\Rightarrow Y\indep A\mid C$),
\emph{weak union} ($Y\indep(A,B)\mid C\Rightarrow Y\indep A\mid(B,C)$), \emph{contraction}
($Y\indep A\mid C$ and $Y\indep B\mid(A,C)\Rightarrow Y\indep(A,B)\mid C$), and, for distributions
with a positive density, \emph{intersection} ($Y\indep A\mid(B,C)$ and
$Y\indep B\mid(A,C)\Rightarrow Y\indep(A,B)\mid C$); see \citet{pearl1988} and
\citet{lauritzen1996}.

\begin{assumption}[Positivity]\label{ass:pos}
$(Y,X)$ has a continuous distribution with a density that is strictly positive on its support,
and the support is a product of open intervals.
\end{assumption}

Under Assumption~\ref{ass:pos} the intersection property holds (positivity on a product set
suffices, and continuity of the density is not needed), there is a unique Markov boundary
$\MB(Y)$, it is contained in every Markov blanket, and it has the pairwise characterisation
$\MB(Y)=\{j: Y\nindep X_j\mid X_{[p]\setminus\{j\}}\}$ \citep{pearl1988}.

For a DAG $G$ on the vertex set $\{Y\}\cup[p]$ we write $\PA(Y)$, $\CH(Y)$ and $\SP(Y)$ for the
parents, children and spouses of $Y$ (vertices other than $Y$ that share a child with $Y$),
$\PC(Y)=\PA(Y)\cup\CH(Y)$ for the vertices adjacent to $Y$, and $\SP^*(Y)=\SP(Y)\setminus\PC(Y)$ for
the spouses that are not adjacent to $Y$. A path between $a$ and $b$ is \emph{active} given a set
$Z$ (with $a,b\notin Z$) if every non-collider on the path is outside $Z$ and every collider on the
path is in $Z$ or has a descendant in $Z$; $Z$ \emph{d-separates} $a$ and $b$, written
$a\dsep b\mid Z$, if no path between them is active given $Z$ \citep{pearl1988,spirtes2000}.

\begin{assumption}[Faithfulness to a DAG]\label{ass:faith}
There is a DAG $G$ on $\{Y\}\cup[p]$ such that, for all disjoint $A$, $B$, $C$,
$X_A\indep X_B\mid X_C$ if and only if $C$ d-separates $A$ and $B$ in $G$.
\end{assumption}

Under Assumptions~\ref{ass:pos} and \ref{ass:faith},
$\MB(Y)=\PA(Y)\cup\CH(Y)\cup\SP(Y)$ \citep{pearl1988,aliferis2010}. Two adjacent vertices are
d-separated by no set, because the path formed by their edge has no intermediate vertex. A spouse
$s\in\SP^*(Y)$ with common child $c$ is d-connected to $Y$ by the path $Y\to c\leftarrow s$ given
any set that contains $c$ or a descendant of $c$.

\subsection{Copulas and regular vines}

For a continuous random vector, Sklar's theorem writes the joint distribution in terms of its
margins and a copula. The copula of a conditional distribution is defined in the same way. A
\emph{regular vine} on $d$ variables is a sequence of trees $T_1,\dots,T_{d-1}$ such that $T_1$
has the variables as nodes, the nodes of $T_{k+1}$ are the edges of $T_k$, and two nodes of
$T_{k+1}$ can be joined only if, as edges of $T_k$, they share a node (the \emph{proximity
condition}) \citep{bedford2002,kurowicka2006,czado2019}. Each edge $e$ has a \emph{conditioned set}
$\{a_e,b_e\}$ and a \emph{conditioning set} $D_e$, and edges of $T_k$ have $|D_e|=k-1$. A
\emph{D-vine} is a regular vine whose trees are paths. It is determined by the order
$(v_1,\dots,v_d)$ of $T_1$, and its edges are $(v_i,v_{i+k};v_{i+1},\dots,v_{i+k-1})$. The number
of regular vines on $d$ variables is $\tfrac{d!}{2}\,2^{\binom{d-2}{2}}$
\citep{moralesnapoles2011}. For $d=21$ it is about $7.6\times10^{70}$.

\begin{lemma}[Pairs appear once]\label{lem:pairs}
In a regular vine on $d$ variables, each of the $\binom d2$ unordered pairs of variables is the
conditioned set of exactly one edge.
\end{lemma}

This is a standard property of regular vines \citep{bedford2002,kurowicka2006}. For a regular vine
$\V$ on $(Y,X)$ and $j\in[p]$ we write $D_j(\V)$ for the conditioning set of the unique edge whose
conditioned set is $\{Y,j\}$.

A \emph{vine copula} assigns a bivariate copula $C_{a_eb_e;D_e}$ to each edge $e$. In general the
copula of $(X_{a_e},X_{b_e})$ given $X_{D_e}=x$ depends on $x$. A distribution is
\emph{simplified} with respect to $\V$ when it does not.

\begin{assumption}[Simplifying assumption]\label{ass:simp}
For the regular vine $\V$ under consideration, and every edge $e$ of $\V$, the conditional copula of
$(X_{a_e},X_{b_e})$ given $X_{D_e}=x$ does not depend on $x$, and we denote it $C_e$. When a statement
involves a set $\W$ of vines, the assumption is required for every $\V\in\W$.
\end{assumption}

Gaussian distributions satisfy Assumption~\ref{ass:simp} for every regular vine, because the
conditional distribution of a pair given any set of other coordinates is bivariate normal with a
correlation (the partial correlation) that does not depend on the conditioning values. Since
conditional copulas are invariant under strictly increasing transformations of each coordinate, the
same holds for every distribution with a Gaussian copula and arbitrary continuous margins.

\begin{lemma}[Independence edges]\label{lem:pi}
Under Assumptions~\ref{ass:pos} and \ref{ass:simp}, for every edge $e$ of $\V$,
$C_e=\Pi$ (the independence copula) if and only if $X_{a_e}\indep X_{b_e}\mid X_{D_e}$.
\end{lemma}

\begin{proof}
By Assumption~\ref{ass:pos} the conditional distribution of $(X_{a_e},X_{b_e})$ given
$X_{D_e}=x$ has continuous margins, so by Sklar's theorem it factorises into its margins if and only
if its copula is $\Pi$. Conditional independence means that this factorisation holds for almost
every $x$. Under Assumption~\ref{ass:simp} the conditional copula equals $C_e$ for every $x$, so
conditional independence holds if and only if $C_e=\Pi$.
\end{proof}

\begin{remark}[Without the simplifying assumption]\label{rem:s2}
Lemma~\ref{lem:pi} uses Assumption~\ref{ass:simp} in both directions. When the assumption fails,
stepwise estimators of simplified vines converge to the partial vine copula. Already in the second
tree, a partial copula equal to $\Pi$ does not imply conditional independence
\citep{bergsma2011,petersen2021}. In trees of order three and higher, \citet{spanhel2019} show that,
in addition, conditional independence does not imply that the corresponding partial copula is
$\Pi$. All population results below that use Lemma~\ref{lem:pi} are therefore exact for
distributions that satisfy their assumptions, such as those with a Gaussian copula. When
Assumption~\ref{ass:simp} fails we have no bound on the resulting selection errors, and the results
serve only as a guide.
\end{remark}

\begin{definition}[Neighbours]\label{def:ne}
For a regular vine $\V$ on $(Y,X)$ with simplified copula, the \emph{neighbours} of $Y$ in $\V$ are
$\nb_\V(Y)=\{j\in[p]: C_{Yj;D_j(\V)}\neq\Pi\}$.
\end{definition}

\section{Vine neighbours and the Markov blanket}\label{sec:theory}

\subsection{Undirected faithfulness and v-structures}

A first idea is to assume that the distribution is faithful to an undirected graph $H$, that is,
$X_A\indep X_B\mid X_C$ if and only if $C$ separates $A$ and $B$ in $H$. Under positivity the
Markov boundary of $Y$ is then the set of vertices adjacent to $Y$ in $H$, and since adjacent vertices of
$H$ are separated by no set, every blanket variable would be a vine neighbour of $Y$ in every vine.
The next result shows that this assumption excludes most distributions of interest.

\begin{proposition}[Undirected faithfulness excludes v-structures]\label{prop:undirected}
Suppose there are distinct variables $a,b,c$ and a set $Z$ with $a,b,c\notin Z$ such that
$X_a\indep X_b\mid X_Z$ and $X_a\nindep X_b\mid X_{Z\cup\{c\}}$. Then the distribution is not
faithful to any undirected graph. In particular, under Assumption~\ref{ass:faith}, if $G$ contains
a v-structure $a\to c\leftarrow b$ with $a$ and $b$ non-adjacent, the distribution is not faithful to
any undirected graph.
\end{proposition}

\begin{proof}
In an undirected graph, if $Z$ separates $a$ and $b$, every path between them meets $Z$, hence
meets $Z\cup\{c\}$, so $Z\cup\{c\}$ also separates them. Faithfulness to an undirected graph $H$
would therefore turn $X_a\indep X_b\mid X_Z$ into separation by $Z$, then separation by $Z\cup\{c\}$,
then $X_a\indep X_b\mid X_{Z\cup\{c\}}$, a contradiction.

For the second claim, $a$ and $b$ are non-adjacent, so some set $Z$ d-separates them: if $b$ is not
a descendant of $a$, the parents of $a$ do; otherwise $a$ is not a descendant of $b$ and the parents
of $b$ do. No set containing $c$
d-separates them, because the path $a\to c\leftarrow b$ is active given any such set; hence
$c\notin Z$. The same path is active given $Z\cup\{c\}$. By Assumption~\ref{ass:faith},
$X_a\indep X_b\mid X_Z$ and $X_a\nindep X_b\mid X_{Z\cup\{c\}}$.
\end{proof}

The v-structure need not involve a spouse of $Y$: two non-adjacent parents $X_1\to Y\leftarrow X_2$
already form one. Most of the data-generating processes simulated in Section~\ref{sec:sim}
contain v-structures (for instance, two parents of $Y$ taken from different independent blocks in
design A, or $Y\to X_{17}\leftarrow X_{15}$ in design B), so results stated under undirected
faithfulness do not cover them. We work with
Assumption~\ref{ass:faith} instead.

\subsection{Characterisation of the neighbours}

\begin{theorem}[Neighbours and d-separation]\label{thm:dsep}
Let $\V$ be a regular vine on $(Y,X)$ and suppose Assumptions~\ref{ass:pos}, \ref{ass:faith} and
\ref{ass:simp} (for $\V$) hold. For every edge $e$ of $\V$, $C_e\neq\Pi$ if and only if $D_e$ does
not d-separate $a_e$ and $b_e$ in $G$. In particular, $j\in\nb_\V(Y)$ if and only if $D_j(\V)$ does
not d-separate $Y$ and $j$.
\end{theorem}

\begin{proof}
By Lemma~\ref{lem:pi}, $C_e\neq\Pi$ if and only if $X_{a_e}\nindep X_{b_e}\mid X_{D_e}$, and by
Assumption~\ref{ass:faith} this holds if and only if $D_e$ does not d-separate $a_e$ and $b_e$. The
second statement is the first applied to the unique edge with conditioned set $\{Y,j\}$
(Lemma~\ref{lem:pairs}).
\end{proof}

\begin{corollary}[Parents and children are always neighbours]\label{cor:pc}
Under the assumptions of Theorem~\ref{thm:dsep}:
\begin{enumerate}[label=(\alph*)]
\item $\PC(Y)\subseteq\nb_\V(Y)$;
\item if $s\in\SP^*(Y)$ and $D_s(\V)$ contains a common child of $Y$ and $s$, or a descendant of
      one, then $s\in\nb_\V(Y)$;
\item if $j\notin\PC(Y)$ and $D_j(\V)$ d-separates $Y$ and $j$, then $j\notin\nb_\V(Y)$; this
      happens, for example, for a spouse $s$ that is marginally independent of $Y$ when its edge
      with $Y$ lies in $T_1$ ($D_s(\V)=\emptyset$).
\end{enumerate}
\end{corollary}

\begin{proof}
(a) Adjacent vertices are d-separated by no set. (b) If $c$ is a common child and $D_s(\V)$
contains $c$ or a descendant of $c$, the path $Y\to c\leftarrow s$ is active given $D_s(\V)$: its
only intermediate vertex is a collider with itself or a descendant in the conditioning set. (c) is
Theorem~\ref{thm:dsep} read in the other direction.
\end{proof}

By Corollary~\ref{cor:pc}(c), a single vine can miss a spouse even in the population. The next
result describes the whole family of vines.

\begin{proposition}[Intersection and union over vines]\label{prop:intersection}
Let $\W$ be the set of all regular vines on $(Y,X)$, and suppose Assumptions~\ref{ass:pos},
\ref{ass:faith} and \ref{ass:simp} (for every $\V\in\W$) hold. Then
\[
\bigcap_{\V\in\W}\nb_\V(Y)=\PC(Y)
\qquad\text{and}\qquad
\MB(Y)\subseteq\bigcup_{\V\in\W}\nb_\V(Y).
\]
\end{proposition}

\begin{proof}
By Corollary~\ref{cor:pc}(a), $\PC(Y)$ is contained in the intersection. Conversely, let $j\notin\PC(Y)$.
Because $G$ is acyclic, $Y$ and $j$ cannot each be a descendant of the other. If $j$ is not a descendant
of $Y$, the parent set $Z=\PA(Y)$ d-separates $Y$ and $j$ (local Markov property); otherwise $Y$ is
not a descendant of $j$ and $Z=\PA(j)$ d-separates them. Let $\V$ be the D-vine with order
$(Y,z_1,\dots,z_k,j,r_1,r_2,\dots)$, where $(z_1,\dots,z_k)$ lists $Z$ and the $r$'s list the remaining
variables. The edge with conditioned set $\{Y,j\}$ is in tree $k+1$ and its conditioning set is
$\{z_1,\dots,z_k\}=Z$. By Theorem~\ref{thm:dsep}, $j\notin\nb_\V(Y)$, so $j$ is not in the
intersection.

For the union, $\PC(Y)$ is contained in every neighbour set. If $s\in\SP^*(Y)$ with common child
$c$, the D-vine with order $(Y,c,s,\dots)$ has the edge $(Y,s;c)$, and $s\in\nb_\V(Y)$ by
Corollary~\ref{cor:pc}(b).
\end{proof}

A natural conjecture is that the Markov blanket equals the intersection of the neighbour sets. By
Proposition~\ref{prop:intersection}, this holds only when $\SP^*(Y)=\emptyset$. The next result does
not need faithfulness. It bounds how often a variable outside the blanket is a neighbour in a random
D-vine with $Y$ at one end.

\begin{proposition}[Random D-vines]\label{prop:dvine}
Suppose Assumption~\ref{ass:pos} holds and Assumption~\ref{ass:simp} holds for every D-vine with $Y$
at one end. Let $\V$ be the D-vine with order $(Y,\pi_1,\dots,\pi_p)$, where $\pi$ is a uniformly
random permutation of $[p]$, and let $k=|\MB(Y)|$. For every $j\notin\MB(Y)$,
$P(j\in\nb_\V(Y))\le k/(k+1)$.
\end{proposition}

\begin{proof}
The edges of $Y$ in this D-vine are $(Y,\pi_i;\pi_1,\dots,\pi_{i-1})$. Suppose $j=\pi_i$ appears
after every element of $\MB(Y)$, so that $D_j(\V)=\{\pi_1,\dots,\pi_{i-1}\}\supseteq\MB(Y)$. From
$Y\indep X_{[p]\setminus\MB}\mid X_{\MB}$, decomposition gives
$Y\indep(X_j,X_{D_j\setminus\MB})\mid X_{\MB}$, and weak union gives $Y\indep X_j\mid X_{D_j}$. By
Lemma~\ref{lem:pi}, the edge copula is $\Pi$ and $j\notin\nb_\V(Y)$. Under a uniform permutation,
the relative order of the $k+1$ variables in $\MB(Y)\cup\{j\}$ is uniform, so $j$ is last among them
with probability $k!/(k+1)!=1/(k+1)$. Hence $P(j\in\nb_\V(Y))\le1-1/(k+1)=k/(k+1)$.
\end{proof}

With $k=3$, a variable outside the blanket can be a neighbour in up to three quarters of the random
D-vines, so raw neighbour sets are poorly suited to voting. Pruning, studied in
Section~\ref{sec:pruning}, removes such variables within each structure and makes low thresholds
usable.

\subsection{Two Gaussian examples}

In both examples the distribution is Gaussian, so Assumption~\ref{ass:simp} holds for every vine,
and an edge copula is $\Pi$ exactly when the corresponding partial correlation is zero.

\begin{example}[A derived variable]\label{ex:derived}
Let $X_1,X_2$ be independent standard normal, $Y=X_1+X_2+\varepsilon$ with $\Var(\varepsilon)=1$,
and $Z=X_1+X_2+\eta$ with $\Var(\eta)=0.1$, all errors independent. The DAG has
$X_1\to Y\leftarrow X_2$ and $X_1\to Z\leftarrow X_2$, so $\MB(Y)=\{X_1,X_2\}$. The correlations are
$\rho_{YZ}=2/\sqrt{3\times2.1}=0.7968$, $\rho_{X_iY}=1/\sqrt3=0.5774$,
$\rho_{X_iZ}=1/\sqrt{2.1}=0.6901$ and $\rho_{X_1X_2}=0$. Dißmann's algorithm \citep{dissmann2013}
builds each tree as a maximum spanning tree. With weights $|\tau|=(2/\pi)\arcsin|\rho|$ (or,
equivalently here, mutual information), $T_1$ is the star centred at $Z$ (weights $0.587$, $0.485$,
$0.485$). The tree $T_2$ joins $(X_1,X_2;Z)$, with
partial correlation $-0.9091$, and, breaking a tie, $(Y,X_1;Z)$, with partial correlation
$0.0629$. In $T_3$ the edge $(Y,X_2;Z,X_1)$ has $0.2887$. Hence $\nb_\V(Y)=\{Z,X_1,X_2\}$: the
variable $Z$, which is outside the blanket, is a neighbour because its edge with $Y$ has an empty conditioning set and the path
$Y\leftarrow X_1\to Z$ is active. In the D-vine $(Y,X_1,X_2,Z)$ the edges of $Y$ have partial
correlations $0.5774$, $0.7071$ and $0$, so $\nb_\V(Y)=\{X_1,X_2\}$. The weak edge $(Y,X_1;Z)$ also
shows why, in samples, a single structure can lose a parent: with $n=300$ such an edge is often not
detected.
\end{example}

\begin{example}[A spouse]\label{ex:spouse}
Let $X_1$ and $Y$ be independent standard normal and $X_2=0.6X_1+0.6Y+\sqrt{0.28}\,\varepsilon$, so
$X_1\to X_2\leftarrow Y$, $\Var(X_2)=1$ and $\MB(Y)=\{X_1,X_2\}$, with $X_1$ a spouse. The partial
correlations are $\rho_{YX_1\mid X_2}=-0.5625$ and $\rho_{YX_2\mid X_1}=0.75$. In the D-vine
$(Y,X_1,X_2)$ the edge $(Y,X_1;\emptyset)$ is $\Pi$ and $\nb_\V(Y)=\{X_2\}$, so the spouse is missed. In
the D-vine $(Y,X_2,X_1)$ the edge $(Y,X_1;X_2)$ has partial correlation $-0.5625$ and both blanket
variables are neighbours. Here Dißmann's algorithm chooses the second structure, because its first
tree avoids the zero-weight pair $\{Y,X_1\}$, but nothing in the theory guarantees this in general.
\end{example}

\section{Pruning}\label{sec:pruning}

Given a candidate set $S$, \emph{pruning} keeps the candidates $j\in S$ such that
$Y\nindep X_j\mid X_{S\setminus\{j\}}$ and removes the others, all at once. In samples each of these
$|S|$ conditional independences is decided by a test at level $\alpha$, and $j$ is kept if its
$p$-value is at most $\alpha$ (Section~\ref{sec:method}). Our implementation uses this single pass. A common alternative removes one candidate at a time, the one with the largest $p$-value, and
recomputes the tests, as in the shrink phase of Grow--Shrink and IAMB
\citep{margaritis1999,tsamardinos2003}. The two coincide in the population when $S$ contains the
boundary (Theorem~\ref{thm:pruning}), and the results below hold for both.

\begin{theorem}[Pruning recovers the boundary]\label{thm:pruning}
Suppose Assumption~\ref{ass:pos} holds and $S\supseteq\MB(Y)$. Then:
\begin{enumerate}[label=(\alph*)]
\item if $j\in S\setminus\MB(Y)$, then $Y\indep X_j\mid X_{S\setminus\{j\}}$;
\item if $j\in\MB(Y)$, then $Y\nindep X_j\mid X_{S\setminus\{j\}}$.
\end{enumerate}
Consequently, population pruning started at $S$ returns $\MB(Y)$, both in a single pass and when
candidates are removed one at a time, in any order.
\end{theorem}

\begin{proof}
Write $M=\MB(Y)$. (a) Since $M$ is a blanket, $Y\indep X_{[p]\setminus M}\mid X_M$. By decomposition,
$Y\indep X_{S\setminus M}\mid X_M$. Write $S\setminus M=\{j\}\cup R$; weak union gives
$Y\indep X_j\mid X_{M\cup R}$, and $M\cup R=S\setminus\{j\}$.

(b) Suppose $j\in M$ and $Y\indep X_j\mid X_{S\setminus\{j\}}$. From the blanket property and weak
union, $Y\indep X_{[p]\setminus S}\mid X_S$. Contraction applied to the two statements gives
$Y\indep(X_j,X_{[p]\setminus S})\mid X_{S\setminus\{j\}}$, so $S\setminus\{j\}$ is a Markov blanket. Under
Assumption~\ref{ass:pos} the boundary is contained in every blanket, so $M\subseteq S\setminus\{j\}$,
contradicting $j\in M$.

For the last claim, a single pass keeps exactly the elements of $M$, by (a) and (b). When
candidates are removed one at a time, (b) applied to the current set shows that no element of $M$ is
ever removed, so the current set always contains $M$; by (a) every other element can be removed. The
procedure therefore stops exactly at $M$.
\end{proof}

Theorem~\ref{thm:pruning} needs neither faithfulness nor the simplifying assumption. These are only
needed to guarantee that the candidates contain the boundary. When $Y$ is at one end of a D-vine,
the candidates can be chosen so that they always do.

\begin{corollary}[Prefix of a D-vine]\label{cor:prefix}
Suppose Assumption~\ref{ass:pos} holds, and Assumption~\ref{ass:simp} holds for the D-vine $\V$ with
order $(Y,\pi_1,\dots,\pi_p)$. Let $K$ be the largest $i$ such that $\pi_i\in\nb_\V(Y)$ (with $K=0$
if there is none). Then $Y\indep X_{\{\pi_{K+1},\dots,\pi_p\}}\mid X_{\{\pi_1,\dots,\pi_K\}}$, so the
prefix $\{\pi_1,\dots,\pi_K\}$ contains $\MB(Y)$, and pruning the prefix returns $\MB(Y)$.
\end{corollary}

\begin{proof}
Let $C=X_{\{\pi_1,\dots,\pi_K\}}$. For $i>K$, the edge $(Y,\pi_i;\pi_1,\dots,\pi_{i-1})$ carries $\Pi$,
so $Y\indep X_{\pi_i}\mid X_{\pi_1},\dots,X_{\pi_{i-1}}$ by Lemma~\ref{lem:pi}. With $i=K+1$ and
$i=K+2$, contraction gives $Y\indep(X_{\pi_{K+1}},X_{\pi_{K+2}})\mid C$; repeating up to $i=p$ gives
the first claim. The prefix is then a blanket and contains $\MB(Y)$, and
Theorem~\ref{thm:pruning} applies.
\end{proof}

Corollary~\ref{cor:prefix} gives a selection rule that does not need faithfulness, but we have not
evaluated it on data. In samples the prefix can be long, because a single spurious rejection late in
the order extends it, and long candidate sets weaken the pruning tests.

When the candidates are the neighbours of an arbitrary vine, they can miss a spouse
(Corollary~\ref{cor:pc}(c)). The next lemma describes what pruning returns in that case. For a vine
$\V$ let $\T(\V)$ be the set of possible outputs of population pruning started at $\nb_\V(Y)$: the
output of the single pass and the outputs of one-at-a-time removal, over all orders.

\begin{lemma}[Output of pruning under DAG faithfulness]\label{lem:output}
Under the assumptions of Theorem~\ref{thm:dsep}, every $T\in\T(\V)$ satisfies
\begin{enumerate}[label=(\roman*)]
\item $T\cap\MB(Y)=\PC(Y)\cup\big(\SP^*(Y)\cap\nb_\V(Y)\big)$;
\item if $\MB(Y)\subseteq\nb_\V(Y)$, then $T=\MB(Y)$.
\end{enumerate}
When $\MB(Y)\not\subseteq\nb_\V(Y)$, $T$ may contain variables outside $\MB(Y)$.
\end{lemma}

\begin{proof}
(i) Elements of $\PC(Y)$ are in $\nb_\V(Y)$ by Corollary~\ref{cor:pc}(a), and they are never removed,
because no set d-separates them from $Y$. Hence, in the single pass and at every step of
one-at-a-time removal, the current set $S$ contains $\PC(Y)$. Let $s\in\SP^*(Y)\cap\nb_\V(Y)$ with
common child $c$. The conditioning set $S\setminus\{s\}$ contains $c\in\PC(Y)$, so the path
$Y\to c\leftarrow s$ is active and $s$ is not removed. Spouses that are not neighbours are not
candidates. (ii) By (i), the starting set and every current set contain $\MB(Y)$, and
Theorem~\ref{thm:pruning} applies.
\end{proof}

Variables outside the blanket can indeed survive in this case. If a spouse $s$ is missing and $s$ has a parent $a$
outside the blanket, the path $Y\to c\leftarrow s\leftarrow a$ is active given any set that contains
$c$ but not $s$, so $a$ survives pruning whenever it is a candidate. In the Gaussian computation of
Section~\ref{sec:vote:illus}, modified so that one spouse has such a parent, this happened in
118 of 1000 random R-vines, always in vines that missed the spouse.

\section{Voting over structures}\label{sec:vote}

\subsection{The procedure}

Let $\V_1,\dots,\V_M$ be regular vines on $(Y,X)$. For each $m$, the sample procedure fits $\V_m$,
reads the sample neighbours of $Y$ and prunes them, producing a set $\hat S_m=\hat S_{\V_m}$. The
frequency of variable $j$ and the vote with threshold $c\in(0,1]$ are
\[
\hat f_j=\frac1M\sum_{m=1}^M\mathbf 1\{j\in\hat S_m\},\qquad
\hat S_c=\{j\in[p]:\hat f_j\ge c\}.
\]
The structures may be drawn at random independently of the data, or chosen from the data, as
Dißmann's algorithm does. We assume that, for fixed data and a fixed structure, $\hat S_\V$ is a
deterministic function of the data (in our implementation the null distributions are simulated
once with a fixed seed).

\subsection{Large-sample limit}

Let $\W$ be the finite set of all regular vines on the $d=p+1$ variables.

\begin{assumption}[Consistent per-structure selection]\label{ass:tests}
For every $\V\in\W$, $P(\hat S_\V\in\T(\V))\to1$ as $n\to\infty$, where $\T(\V)$ is the set of
population pruning outputs defined before Lemma~\ref{lem:output}.
\end{assumption}

Assumption~\ref{ass:tests} holds, for instance, if every edge test and every pruning test that the
procedure can perform on $\V$ has type I and type II error probabilities tending to zero, since only
finitely many tests are involved. This requires levels $\alpha_n\to0$ with power tending to one,
including the effect of estimating the $h$-functions, and, with Monte Carlo $p$-values, a number of
null draws $B_n$ with $1/(B_n+1)\le\alpha_n$. We have not proved that our tests have these
properties. A test at fixed level $\alpha$ does not satisfy this. In practice we use $\alpha=0.05$.

For the structures actually used, define the \emph{reach counts}
\[
N_s=\#\{m:s\in\nb_{\V_m}(Y)\}\quad(s\in\SP^*(Y)),\qquad
B=\#\{m:\MB(Y)\not\subseteq\nb_{\V_m}(Y)\},
\]
computed with the population neighbour sets. Both are random when the structures are random or
data-dependent.

\begin{theorem}[Limit of the vote]\label{thm:vote}
Fix $d$ and $M$. Suppose Assumptions~\ref{ass:pos} and \ref{ass:faith} hold,
Assumption~\ref{ass:simp} holds for every $\V\in\W$, and Assumption~\ref{ass:tests} holds. Let
$c\in(0,1]$. Then, as $n\to\infty$,
\begin{enumerate}[label=(\alph*)]
\item $P\big(\PC(Y)\subseteq\hat S_c\big)\to1$;
\item for every $s\in\SP^*(Y)$, $\big|P(s\in\hat S_c)-P(N_s\ge cM)\big|\to0$;
\item for every $j\notin\MB(Y)$, $\limsup\big\{P(j\in\hat S_c)-P(B\ge cM)\big\}\le0$;
\item $\liminf\big\{P(\hat S_c=\MB(Y))-P\big(\min_{s\in\SP^*(Y)}N_s\ge cM,\ B<cM\big)\big\}\ge0$,
      with the convention that the minimum over an empty set is $+\infty$.
\end{enumerate}
This holds whether the structures are random, data-dependent, or both. The limits are written as
differences because, when a structure is chosen from the data, the distributions of $N_s$ and $B$
depend on $n$. When all structures are drawn independently of the data, they do not, and (b)--(d)
become statements about fixed probabilities.
\end{theorem}

\begin{proof}
Let $E=\{\hat S_\V\in\T(\V)\text{ for every }\V\in\W\}$. Since $\W$ is finite, the union bound and
Assumption~\ref{ass:tests} give $P(E^c)\le\sum_{\V\in\W}P(\hat S_\V\notin\T(\V))\to0$. On $E$, each
$\hat S_m$ belongs to $\T(\V_m)$, however $\V_m$ was chosen, because $\V_m\in\W$. By
Lemma~\ref{lem:output}(i), on $E$: $\hat f_j=1$ for $j\in\PC(Y)$; $\hat f_s=N_s/M$ for
$s\in\SP^*(Y)$; and, for $j\notin\MB(Y)$, $j\in\hat S_m$ is possible only if
$\MB(Y)\not\subseteq\nb_{\V_m}(Y)$, by Lemma~\ref{lem:output}(ii), so $\hat f_j\le B/M$. Hence, on
$E$, $\PC(Y)\subseteq\hat S_c$; $s\in\hat S_c$ if and only if $N_s\ge cM$; $j\notin\MB(Y)$ can be in
$\hat S_c$ only if $B\ge cM$; and $\hat S_c=\MB(Y)$ whenever $\min_sN_s\ge cM$ and $B<cM$. For two
events $A_1,A_2$ with $A_1\cap E\subseteq A_2$, $P(A_1)\le P(A_2)+P(E^c)$. Applied to these
inclusions (in both directions for (b)), this gives
$P(\PC(Y)\subseteq\hat S_c)\ge1-P(E^c)$, $|P(s\in\hat S_c)-P(N_s\ge cM)|\le P(E^c)$,
$P(j\in\hat S_c)\le P(B\ge cM)+P(E^c)$ and
$P(\hat S_c=\MB(Y))\ge P(\min_sN_s\ge cM,\,B<cM)-P(E^c)$, and $P(E^c)\to0$.
\end{proof}

\begin{corollary}[No spouses outside the parent--child set]\label{cor:nospouse}
Under the assumptions of Theorem~\ref{thm:vote}, if $\SP^*(Y)=\emptyset$ (for example, when $Y$ has
no children), then $P(\hat S_c=\MB(Y))\to1$ for every $c\in(0,1]$.
\end{corollary}

\begin{proof}
If $\SP^*(Y)=\emptyset$ then $\MB(Y)=\PC(Y)\subseteq\nb_\V(Y)$ for every $\V$, so $B=0$ and the
condition on $N_s$ is empty. Apply Theorem~\ref{thm:vote}(d).
\end{proof}

Theorem~\ref{thm:vote} explains the role of the threshold. When the blanket contains spouses, the
threshold must lie below the fraction of structures in which each spouse is reached, and above the
fraction of structures that can let a variable outside the blanket through. A threshold of $0.5$ is
therefore not a safe default. It loses every spouse reached by fewer than half of the structures,
even with infinite data. When there are no spouses outside $\PC(Y)$, every threshold works in the limit,
and the choice of $c$ is a finite-sample matter (Theorem~\ref{thm:finite}).

The window for $c$ can be empty. For a fixed collection of population outputs, the vote equals
$\MB(Y)$ if and only if $\max_{j\notin\MB(Y)}f_j<c\le\min_{j\in\MB(Y)}f_j$, where $f_j$ is the
fraction of outputs containing $j$ (a constraint is dropped when its set is empty). The condition
of Theorem~\ref{thm:vote}(d), stated through $B$, is sufficient but can be conservative.

\begin{example}[No threshold works]\label{ex:nothreshold}
Let $A,Y,\varepsilon_S,\varepsilon_C$ be independent standard normal, $S=A+\varepsilon_S$ and
$C=Y+S+\varepsilon_C$, so $A\to S\to C\leftarrow Y$ and $\MB(Y)=\{S,C\}$. In the D-vine $(S,Y,C,A)$
the edges of $Y$ are $(Y,S;\emptyset)$, $(Y,C;\emptyset)$ and $(Y,A;C)$, with partial correlations
$0$, $1/2$ and $-1/3$. The neighbours are $\{C,A\}$, and both survive pruning, $A$ through the active
path $Y\to C\leftarrow S\leftarrow A$. In the D-vine $(A,Y,C,S)$ the partial correlations are $0$,
$1/2$ and $\rho_{YS\mid C}=-1/\sqrt3$, and pruning returns $\{C,S\}$. Voting over these two
structures in equal proportions gives $f_C=1$ and $f_S=f_A=1/2$, so the vote is $\{C,S,A\}$ for
$c\le1/2$ and $\{C\}$ for $c>1/2$: no threshold returns $\MB(Y)$, even in the population.
\end{example}

A final pruning of the voted set would remove $A$ here, because $Y\indep A\mid(C,S)$. More
generally, by Theorem~\ref{thm:pruning}, pruning the population vote returns $\MB(Y)$ whenever the
vote contains $\MB(Y)$, which replaces the window condition by a coverage condition. We have not
evaluated this variant on data. Its sample behaviour would require consistent tests on the new,
larger candidate sets.

\subsection{A population computation}\label{sec:vote:illus}

To illustrate Theorem~\ref{thm:vote} we computed the population quantities for a Gaussian analogue of
the children-and-spouses design of Section~\ref{sec:sim}, in which Assumption~\ref{ass:simp} holds
for every vine. The DAG has three latent factors, each a parent of one block of five covariates
($X_0,\dots,X_4$; $X_5,\dots,X_9$; $X_{10},\dots,X_{14}$); parents $X_0,X_5,X_{10}\to Y$; children
$Y\to X_{17}\leftarrow X_{15}$ and $Y\to X_{18}\leftarrow X_{16}$; and a grandchild $X_{17}\to X_{19}$.
Thus $\MB(Y)=\{0,5,10,15,16,17,18\}$ and $\SP^*(Y)=\{15,16\}$. Strictly, this DAG has latent
vertices, so Assumption~\ref{ass:faith} holds for the larger vertex set rather than for the observed
variables. Theorem~\ref{thm:dsep} holds with d-separation in the larger DAG, as long as only
observed variables are conditioned on. Lemma~\ref{lem:output} and Theorem~\ref{thm:vote} also use
that the Markov boundary of $Y$ among the observed variables consists of its observed parents,
children and spouses, which does not follow in general: in $Y\leftarrow L\to X$ with $L$ latent,
the boundary is $\{X\}$. We therefore checked by computation that the stated set is the Markov
boundary here and that
every covariate not adjacent to $Y$ is d-separated from it by observed variables, as
Proposition~\ref{prop:intersection} requires. Neighbour sets and pruning outputs
were computed exactly with d-separation, which by Theorem~\ref{thm:dsep} is equivalent to testing
whether the partial correlation of each edge vanishes. For five linear Gaussian models with random
coefficients we checked this equivalence on the 42{,}000 edges of 40 random vines per model (20
R-vines and 20 D-vines), without discrepancies. Random R-vines were generated tree by tree as maximum spanning trees, under the
proximity condition, with independent uniform edge weights, and random D-vines have $Y$ at one end and a
uniformly random order of the covariates.

Over 1000 structures of each kind, a spouse was a neighbour (and, by Lemma~\ref{lem:output},
survived pruning) in $41.3\%$ of the random R-vines, $41.4\%$ of the D-vines with $Y$ in a random
position, and $58.1\%$ of the D-vines with $Y$ at one end. These figures average over the two spouses, which are reached at
different rates (Appendix~\ref{app:spouses}). Recovery of the whole blanket depends on the less
reached one. Parents and children were neighbours in
all structures, and no variable outside the blanket survived pruning. The population version of
Dißmann's algorithm, with weights $\arcsin|\rho|$, returned exactly $\MB(Y)$ in 20 of 20 random
linear models. For the mixture used by our method (one Dißmann structure, 15 random R-vines and 4
random D-vines with $Y$ at one end; $M=20$), we simulated 3000 sets of structures and computed the
probability that the population vote equals $\MB(Y)$:
\begin{center}
\begin{tabular}{@{}lcccccc@{}}
\toprule
Threshold $c$ & 0.05 & 0.10 & 0.25 & 0.35 & 0.40 & 0.50\\
$P(\text{vote}=\MB(Y))$ & 1.000 & 1.000 & 0.954 & 0.746 & 0.570 & 0.183\\
\bottomrule
\end{tabular}
\end{center}
Since no variable outside the blanket survives pruning in any structure of this design, these
probabilities were computed from the exact window condition, and each is the probability that both
spouses are reached in at least $cM$ structures. The sufficient condition of
Theorem~\ref{thm:vote}(d) is far more conservative here: most structures miss at least one spouse,
so $B<cM$ almost never holds and the lower bound it gives is close to zero.
The mean reach frequency of a spouse was $0.478$, close to the weighted average
$(15\times0.413+4\times0.581+1)/20=0.476$. With finite samples, low thresholds admit more false
positives, which is why we did not use $c=0.05$ (Section~\ref{sec:sim}).

\subsection{Finite-sample bounds}

Suppose now that the structures $\V_1,\dots,\V_{M}$ are independent, $\V_m\sim Q_m$, and independent of
the data $\mathcal D$; the $Q_m$ need not be equal. Define
\[
p^{(m)}_j(\mathcal D)=Q_m\big(\{\V: j\in\hat S_\V(\mathcal D)\}\big),\qquad
\bar p_j(\mathcal D)=\frac1M\sum_{m=1}^Mp^{(m)}_j(\mathcal D),\qquad
\bar\pi_j=\E\,\bar p_j(\mathcal D).
\]

\begin{theorem}[Finite-sample bounds]\label{thm:finite}
Under the conditions just stated:
\begin{enumerate}[label=(\alph*)]
\item $\E\hat f_j=\bar\pi_j$ and
      $\sigma_j^2:=\Var\hat f_j=\Var\bar p_j(\mathcal D)+\frac1{M^2}\sum_{m=1}^M
      \E\big[p_j^{(m)}(\mathcal D)\{1-p_j^{(m)}(\mathcal D)\}\big]$;
\item if $\bar\pi_j<c$, then $P(j\in\hat S_c)\le\sigma_j^2/\{\sigma_j^2+(c-\bar\pi_j)^2\}$;
\item if $\bar\pi_j>c$, then $P(j\notin\hat S_c)\le\sigma_j^2/\{\sigma_j^2+(\bar\pi_j-c)^2\}$;
\item for every $c\in(0,1)$, $P(j\in\hat S_c)\le\bar\pi_j/c$ and
      $P(j\notin\hat S_c)\le(1-\bar\pi_j)/(1-c)$.
\end{enumerate}
If, in addition, one more structure is chosen from the data (so the vote uses $M+1$ structures), let
$g_j$ be the frequency of $j$ among the $M$ independent structures. Then
$P(j\in\hat S_c)\le P\{g_j\ge((M+1)c-1)/M\}$ and $P(j\notin\hat S_c)\le P\{g_j<(M+1)c/M\}$, and
(b)--(d) apply to $g_j$ with these thresholds.
\end{theorem}

\begin{proof}
(a) Given $\mathcal D$, the indicators $\mathbf 1\{j\in\hat S_{\V_m}(\mathcal D)\}$ are independent
Bernoulli variables with means $p^{(m)}_j(\mathcal D)$, because the $\V_m$ are independent of each other
and of $\mathcal D$. Hence $\E(\hat f_j\mid\mathcal D)=\bar p_j(\mathcal D)$ and
$\Var(\hat f_j\mid\mathcal D)=M^{-2}\sum_mp^{(m)}_j(1-p^{(m)}_j)$. The law of total expectation and the
law of total variance give (a).
(b) and (c) follow from Cantelli's inequality, $P(W-\E W\ge t)\le\Var W/(\Var W+t^2)$ for $t>0$,
applied to $W=\hat f_j$ with $t=c-\bar\pi_j$ and to $W=-\hat f_j$ with $t=\bar\pi_j-c$.
(d) is Markov's inequality applied to $\hat f_j$ and to $1-\hat f_j$.
For the last claim, write $\hat f_j=(Mg_j+b)/(M+1)$ with $b\in\{0,1\}$. Then $\hat f_j\ge c$ implies
$Mg_j\ge(M+1)c-1$, and $Mg_j\ge(M+1)c$ implies $\hat f_j\ge c$.
\end{proof}

With $M+1=20$ structures and $c=0.25$, the modified thresholds are $4/19\approx0.211$ and
$5/19\approx0.263$.

\begin{remark}[When voting helps]
If $M=1$, then $\sigma_j^2=\bar\pi_j(1-\bar\pi_j)$. If all $Q_m$ are equal, $\bar p_j=p^{(1)}_j$ does
not depend on $M$, and as $M$ grows $\sigma_j^2$ decreases to $\Var\bar p_j(\mathcal D)$, and $\Var\bar p_j\le\bar\pi_j(1-\bar\pi_j)$ because
$0\le\bar p_j\le1$ implies $\E\bar p_j^2\le\E\bar p_j$. Voting therefore removes the variability that
comes from the choice of structure, not the variability that comes from the data. In the
children-and-spouses simulations with monotone signal, a spouse had empirical inclusion probability
$0.451$ per structure and the empirical variance of its vote frequency was $0.018$, about
$0.451\times0.549/0.018\approx14$ times smaller than for a single structure. One of the 20
structures is Dißmann's, which depends on the data, so the bound must be applied to the frequency
$g_j$ over the other 19 with the threshold $5/19\approx0.263$. Using the same empirical values as an
approximation to the moments of $g_j$, the bound (c) for losing the spouse is
$0.018/\{0.018+(0.451-0.263)^2\}\approx0.34$, while the observed loss rate was $0.067$. Because the
moments are estimated, and those of 20 structures stand in for those of 19, this value is an
illustration, not a certified bound.
\end{remark}

\section{Nonparametric implementation}\label{sec:method}

\subsection{Pair copulas and the edge test}

All computations use pseudo-observations $u_{ij}=r_{ij}/(n+1)$, where $r_{ij}$ is the rank of the
$i$th observation of variable $j$. For an edge with inputs $(u_i,v_i)_{i\le n}$, let
$s_i=\Phi^{-1}(u_i)$ and $t_i=\Phi^{-1}(v_i)$, let $\varphi_b(z)=\varphi(z/b)/b$ with $\varphi$ the
standard normal density, and $b=n^{-1/6}$. The copula density of an edge is estimated on the
probit scale \citep{geenens2017}, with a Gaussian product kernel and the ratio normalisation
\[
\hat c(u,v)=\frac{\hat f(s,t)}{\hat f_S(s)\,\hat f_T(t)},\qquad
\hat f(s,t)=\frac1n\sum_k\varphi_b(s-s_k)\varphi_b(t-t_k),\quad
\hat f_S(s)=\frac1n\sum_k\varphi_b(s-s_k),
\]
where $s=\Phi^{-1}(u)$, $t=\Phi^{-1}(v)$ and $\hat f_T$ is defined like $\hat f_S$. The dependence on
an edge is measured by the leave-one-out estimate of the copula mutual information,
\[
\hat I=\frac1n\sum_{i=1}^n\log\hat c_{-i}(u_i,v_i),
\]
where $\hat c_{-i}$ is computed without observation $i$. Mutual information is zero if and only if
the copula is $\Pi$, so the test can detect non-monotone dependence, and no monotone pair-copula
family is needed. The ratio $\hat c$ is used only to compute $\hat I$ and, in the D-vine regression
baseline of Section~\ref{sec:sim}, the edge log-likelihood. It is not itself a copula density in
finite samples (Appendix~\ref{app:kernel}).

\begin{lemma}[Distribution-free null]\label{lem:null}
If the $n$ pairs of inputs of an edge are independent and identically distributed, and the two
inputs are independent of each other with continuous distributions, the distribution of $\hat I$
depends only on $n$.
\end{lemma}

\begin{proof}
$\hat I$ is a function of the two rank vectors (the bandwidth depends only on $n$), and it is a sum
over observations, so it does not change when the $n$ pairs are listed in another order. Listing them
in increasing order of the first input, $\hat I$ becomes a function of the permutation formed by the
ranks of the second input. Under the assumptions there are no ties with probability one, and, by
exchangeability, this permutation is uniform on the $n!$ permutations of $\{1,\dots,n\}$ whatever the
margins. Hence the distribution of $\hat I$ depends only on $n$.
\end{proof}

We therefore simulate the null distribution of $\hat I$ once for each sample size, with a fixed seed,
and compute Monte Carlo $p$-values $(1+\#\{b:\hat I_b\ge\hat I\})/(B+1)$ from $B=2000$ null draws.
The smallest attainable $p$-value is $1/2001$. An edge is declared dependent if $p\le\alpha=0.05$,
and otherwise it receives the independence copula. Appendix~\ref{app:null} discusses when these
$p$-values are exact.

The $h$-function of a dependent edge is the leave-one-out kernel estimate of the conditional
distribution function,
\[
\hat h(u_i\mid v_i)=\frac{\sum_{k\ne i}\varphi_b(t_i-t_k)\,\Phi\{(s_i-s_k)/b\}}{\sum_{k\ne i}\varphi_b(t_i-t_k)},
\]
and its values are converted back to pseudo-observations before they are used in the next tree. An
independence edge has $h(u\mid v)=u$.

Mutual information is the classical criterion for tree-structured approximations
\citep{chowliu1968}. Kernel estimation of mutual information goes back to \citet{joe1989}, and
kernel estimators of the pair copulas of simplified vines were studied by \citet{nagler2016} and
\citet{nagler2017}. \citet{holmsen2026} use nonparametric pair copulas in fixed D-vines to estimate
the mutual information between random vectors. We use it edge by edge, both to choose the structure
and to test independence.

\subsection{Structures, pruning and vote}

\begin{algorithm}[t]
\caption{Voting over vine structures (low-dimensional version)}\label{alg:vote}
\begin{algorithmic}[1]
\Require data $(y_i,x_i)_{i\le n}$; $\alpha=0.05$; $M=20$; $c=0.25$
\State compute pseudo-observations of $(Y,X)$
\For{$m=1,\dots,M$}
  \If{$m=1$} \State fit $\V_1$ with Dißmann's algorithm, edge weights $\hat I$
  \ElsIf{$m\le16$} \State draw a random R-vine $\V_m$ (maximum spanning trees with independent uniform weights, under the proximity condition)
  \Else \State draw a random D-vine $\V_m$ with $Y$ at one end and the covariates in random order
  \EndIf
  \State fit the pair copulas of $\V_m$ tree by tree, testing each edge as in Section~\ref{sec:method}
  \State $S\gets$ sample neighbours of $Y$ in $\V_m$
  \If{$|S|\ge2$} \Comment{pruning, single pass}
    \State for each $j\in S$, compute the $p$-value $p_j$ of $Y\indep X_j\mid X_{S\setminus\{j\}}$ with the last edge of the D-vine $(Y,S\setminus\{j\},X_j)$
    \State $S\gets\{j\in S:p_j\le\alpha\}$
  \EndIf
  \State $\hat S_m\gets S$
\EndFor
\State \Return $\hat S_c=\{j:\#\{m:j\in\hat S_m\}\ge cM\}$
\end{algorithmic}
\end{algorithm}

Algorithm~\ref{alg:vote} summarises the low-dimensional version used in the simulations. In
Dißmann's structure, the spanning tree of each level is chosen with the estimated mutual information
of every admissible pair as its weight. The edges of the chosen tree are then tested, and those that
are not significant receive $\Pi$.

The pruning test for $Y\indep X_j\mid X_{S\setminus\{j\}}$ builds the D-vine that has $Y$ at one end,
$X_j$ at the other and the remaining candidates in between. It computes the inputs of the last edge
$(Y,X_j;S\setminus\{j\})$ through the $h$-function recursion and applies the mutual-information test
to them. Under Assumption~\ref{ass:simp} for that D-vine, Lemma~\ref{lem:pi} makes this a test of
conditional independence. All tests of a pass use the same candidate set, so the order in which they
are computed does not matter. A single neighbour is kept without a pruning test, because it has
already passed the test of its edge with $Y$ (Appendix~\ref{app:single}). With $c=0.25$ and $M=20$, a variable is selected if it survives pruning in at least five structures.

\paragraph{High-dimensional version.} With $p=150$ and $n=100$, random R-vines truncated after a few
trees rarely place the blanket variables next to $Y$. In a preliminary run, the neighbours of $Y$ in
such a vine consisted of a single variable outside the blanket. The high-dimensional version
therefore uses Dißmann's structure and 19 perturbed versions of it, in which the weight of every pair
in every tree, $\max(\hat I,0)+10^{-6}$, is multiplied by $\exp(0.5Z)$ with $Z$ standard normal,
independently across pairs and structures, and all vines are truncated after $K=10$ trees (edges in
later trees receive $\Pi$). These
structures depend on the data, so Theorem~\ref{thm:finite} does not apply to this version, and the
finite union bound in Theorem~\ref{thm:vote} is of little practical value when $d=151$. Truncation
also sets to $\Pi$ edges that need not carry the independence copula, so Corollary~\ref{cor:pc}(a)
does not hold for edges of $Y$ beyond tree $K$, even in the population. The theory of
Sections~\ref{sec:theory}--\ref{sec:vote} does not cover the truncated version.

\paragraph{Cost.} A kernel step on an edge costs $O(n^2)$ operations, and a pruning test with $m$
candidates fits a D-vine on $m+1$ variables, with $m(m+1)/2$ edges. In our runs the vote took about 30 seconds per
data set with $n=300$ and $p=20$, against less than one second for D-vine regression, and about 70
seconds against about 2 seconds with $n=100$ and $p=150$.

\paragraph{Software.} The method and the simulations were implemented in Python. An independent port
to R, with the kernel operations in C++, reproduced the mutual-information and $h$-function values of
the Python implementation to within $5\times10^{-9}$ on eight fixed data sets, and returned the same
Dißmann-plus-pruning selection in seven of the eight. In the eighth the two selections differed in
one of their three variables, a discrepancy we have not yet traced. Code and per-replicate results
will be made publicly available upon publication.

\section{Simulation studies}\label{sec:sim}

\subsection{Protocol}

Each design was first explored with one set of seeds and then validated with new seeds and a rule
fixed before running. The threshold $c=0.35$ was chosen on the exploration data of the parents-only
design (A below) and validated on new seeds of that design. The threshold $c=0.25$ was chosen on the
exploration data of the children-and-spouses design (B). It was then fixed for the validation of B
and for designs C, D and E, which were run only once, with new seeds and the rule stated in advance.

In every validation the primary comparison was a two-sided Wilcoxon signed-rank test on the paired
per-replicate $F_1$ scores of the vote and of nonparametric D-vine regression. For a selected set
$\hat S$, $F_1=2\,TP/(2\,TP+FP+FN)$, where $TP$, $FP$ and $FN$ count true positives, false
positives and false negatives with respect to $\MB(Y)$. We report the mean difference in $F_1$, the
numbers of replicates won, tied and lost, and, where computed, a bootstrap 95\% confidence interval
for the mean difference. Secondary comparisons use Holm's correction within a design. We also report
recall, precision, the mean number of false positives and the frequency of exact recovery.

Three caveats apply to these tests. The Wilcoxon test is a rank test of symmetry of the paired
differences about zero, not a test of the mean difference. Zero differences, which are frequent
because $F_1$ takes few values, were discarded before the test, and the $p$-values are those of
\texttt{scipy.stats.wilcoxon} with its default settings. A non-significant result is not evidence of
equivalence, since no equivalence margin was specified. Finally, when a design has several scenarios
or signals, replicate $r$ uses the same seed in each of them. Units that share $r$ therefore share
random numbers and need not be independent, and our $p$-values and bootstrap intervals, which treat
units as independent, may be too small.

\subsection{Methods compared}

\begin{description}[leftmargin=0pt,itemsep=3pt]
\item[Vote.] Algorithm~\ref{alg:vote} with $c=0.25$, and $c=0.35$ as a reference. Designs D and E
      use the high-dimensional version of Section~\ref{sec:method}.
\item[Dißmann + pruning.] The first structure of the vote alone.
\item[DVR-NP.] Our implementation of D-vine regression \citep{kraus2017}: $Y$ at one end of a D-vine,
      forward selection of the covariate whose new edge with $Y$ most increases the conditional
      log-likelihood, and stopping when the AIC of that edge is no longer negative. It uses the same
      kernel estimator as the vote, with the effective degrees of freedom of an edge computed as the
      sum of the self-influences of the kernel fit.
\item[vinereg-py.] A Python translation of the R package \texttt{vinereg} \citep{kraus2017}, version
      0.13.0, with nonparametric pair copulas and AIC: quadratic local-likelihood estimation on the
      probit scale, the package's bandwidth rule and effective degrees of freedom, and selection
      between the independence copula and the nonparametric fit at every edge. It uses rank-based
      margins and omits some features of the package (Section~\ref{sec:discussion}).
\item[Markov blanket algorithms.] IAMB \citep{tsamardinos2003}, Grow--Shrink \citep{margaritis1999},
      HITON-PC \citep{aliferis2010} and PC-simple \citep{buhlmann2010}, implemented in Python, each with
      two conditional independence tests: Fisher's $z$ on normal scores of the ranks (Fz) and our
      nonparametric test (NP). HITON-PC and PC-simple used conditioning sets of size at most three.
      In design B the algorithms test any pair of variables, as required to find spouses.
\end{description}

\subsection{Designs}

All designs use $n$ observations of $Y$ and $p$ covariates, with seeds $s_0+r$ for replicate $r$.
In this section, as in Section~\ref{sec:vote:illus}, covariates are indexed from $0$.

\paragraph{A: parents only} ($n=300$, $p=20$; exploration $s_0=300{,}000$, validation $s_0=500{,}000$;
25 replicates per scenario). The blanket consists of three covariates that are parents of $Y$, and
$Y=f(X_{\MB})+\text{noise}$, with $f$ monotone or non-monotone. Covariates come either in independent
blocks of five, with Clayton, Gaussian or rotated Clayton dependence within blocks, or in an AR(1)
pattern. The blanket is \emph{concentrated} ($\{X_0,X_1,X_2\}$, in one block) or \emph{dispersed}
($\{X_0,X_5,X_{10}\}$). The six scenarios are: blocks, dispersed, monotone; blocks, concentrated,
monotone; AR(1), dispersed, monotone; blocks, dispersed, non-monotone; AR(1), dispersed,
non-monotone; and the first scenario with two near-deterministic derived covariates
$Z_0+Z_1+0.05\varepsilon_1$ and $Z_5+Z_6+0.05\varepsilon_2$ added ($p=22$), where $Z_j$ are normal
scores of the covariates. The derived covariates are outside the blanket.

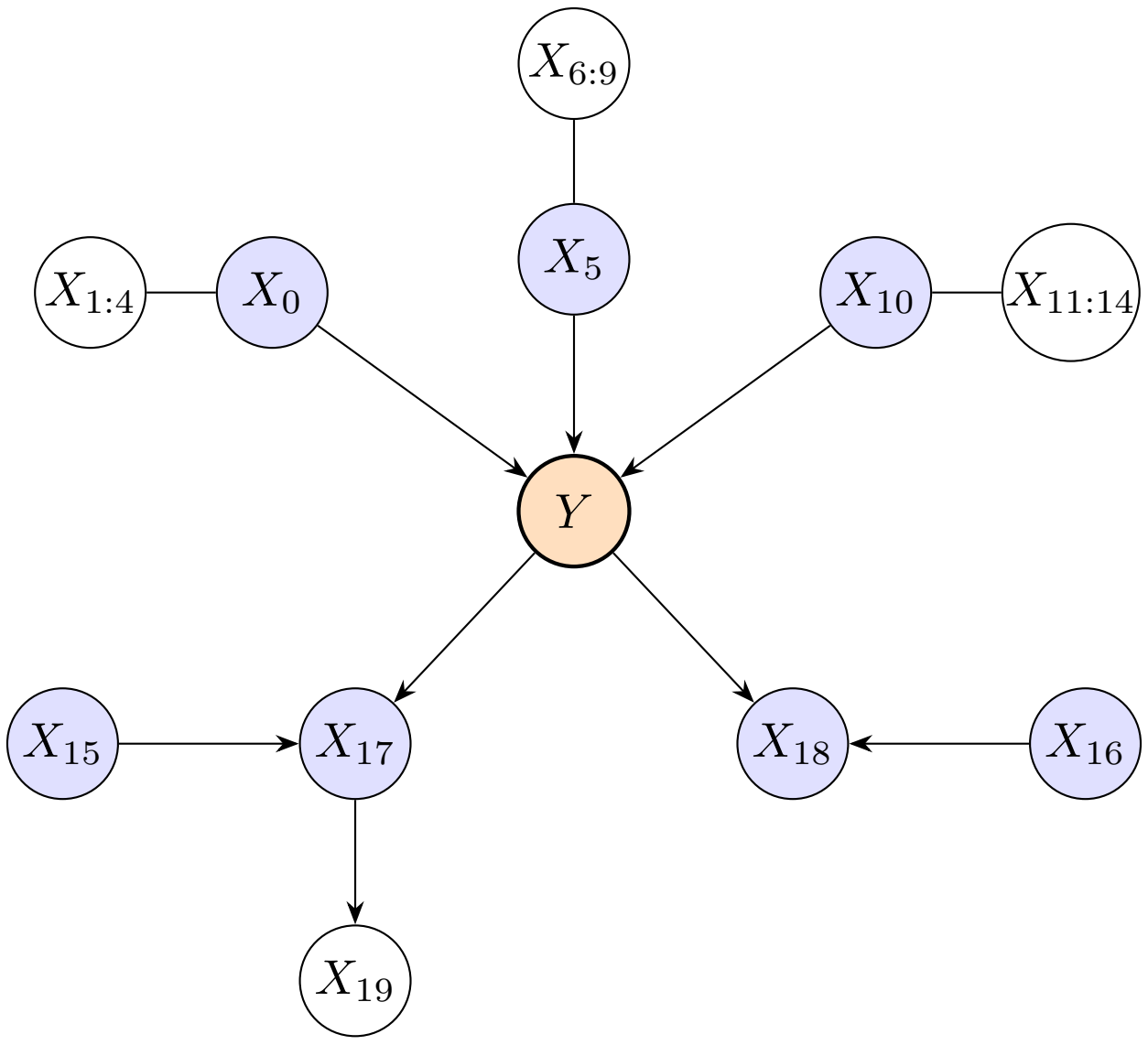
\begin{figure}[t]
\centering
\begin{tikzpicture}[>=Stealth, node distance=1.1cm,
  v/.style={circle,draw,minimum size=8mm,inner sep=0pt,font=\small},
  mb/.style={v,fill=blue!12},
  resp/.style={v,fill=orange!25,thick}]
\node[resp] (Y) {$Y$};
\node[mb,above left=1.0cm and 1.6cm of Y] (P0) {$X_0$};
\node[mb,above=1.0cm of Y] (P5) {$X_5$};
\node[mb,above right=1.0cm and 1.6cm of Y] (P10) {$X_{10}$};
\node[v,left=0.5cm of P0] (B0) {$X_{1:4}$};
\node[v,above=0.6cm of P5] (B5) {$X_{6:9}$};
\node[v,right=0.5cm of P10] (B10) {$X_{11:14}$};
\node[mb,below left=1.1cm and 1.0cm of Y] (C17) {$X_{17}$};
\node[mb,below right=1.1cm and 1.0cm of Y] (C18) {$X_{18}$};
\node[mb,left=1.3cm of C17] (S15) {$X_{15}$};
\node[mb,right=1.3cm of C18] (S16) {$X_{16}$};
\node[v,below=0.9cm of C17] (G19) {$X_{19}$};
\draw[->] (P0)--(Y); \draw[->] (P5)--(Y); \draw[->] (P10)--(Y);
\draw[-] (B0)--(P0); \draw[-] (B5)--(P5); \draw[-] (B10)--(P10);
\draw[->] (Y)--(C17); \draw[->] (Y)--(C18);
\draw[->] (S15)--(C17); \draw[->] (S16)--(C18);
\draw[->] (C17)--(G19);
\end{tikzpicture}
\caption{Design B. Shaded nodes form $\MB(Y)$: parents $X_0,X_5,X_{10}$, children $X_{17},X_{18}$ and
spouses $X_{15},X_{16}$. Undirected segments indicate within-block dependence. The grandchild
$X_{19}$ is outside the blanket.}\label{fig:dagB}
\end{figure}

\paragraph{B: children and spouses} ($n=300$, $p=20$; exploration $s_0=800{,}000$, 25 replicates per
signal; validation $s_0=900{,}000$, 30 replicates per signal). Covariates $X_0,\dots,X_{14}$ form three
blocks of five as in design A, on the normal scale. The parents are $X_0,X_5,X_{10}$ and
$Y=f(X_0,X_5,X_{10})+\text{noise}$, with the noise variance chosen so that $f$ accounts for 60\% of
the variance of $Y$. The spouses $X_{15},X_{16}$ are independent standard normal; with $\tilde Y$ the
standardised response and independent standard normal errors $e_1,e_2,e_3$,
\[
X_{17}=g_1(\tilde Y)+0.8X_{15}+0.6e_1,\qquad X_{18}=g_2(\tilde Y)+0.8X_{16}+0.6e_2,\qquad
X_{19}=X_{17}+0.7e_3.
\]
In the monotone version $f$ is monotone and $g_1(y)=g_2(y)=0.8y$; in the non-monotone version $f$ is
non-monotone, $g_1(y)=0.8(y^2-1)/\sqrt2$ and $g_2(y)=0.8(|y|-0.798)/0.603$. The blanket is
$\{X_0,X_5,X_{10},X_{15},X_{16},X_{17},X_{18}\}$. The grandchild $X_{19}$ depends on $Y$ but is outside
it (Figure~\ref{fig:dagB}).

\paragraph{C: random networks} ($n=300$, $p=20$; $s_0=1{,}000{,}000$; 100 networks). Each network
draws 1--4 parents of $Y$, 0--3 children, 0--2 spouses per child (at most 4 in total), 0--2
grandchildren and, with probability $1/2$, an ancestor for each parent; the remaining covariates are
noise in correlated blocks. Each edge uses a random function, monotone with probability $0.6$ and
non-monotone otherwise. The draw produced 62 networks with children and spouses, 12 with children but
no spouses and 26 with parents only, and the mean blanket size was $5.6$.

\paragraph{D: children and spouses in high dimension} ($n=100$, $p=150$; $s_0=2{,}000{,}000$; 20
replicates per signal). Design B with 145 block covariates, of which $X_0,X_5,X_{10}$ are the parents;
the spouses are $X_{145},X_{146}$, the children $X_{147},X_{148}$ and the grandchild $X_{149}$.

\paragraph{E: varied networks in high dimension} ($n=100$, $p=150$; $s_0=3{,}000{,}000$; 60
networks). Each network draws 1--5 parents, 0--3 children, 0--2 spouses per child (at most 4), 0--2
grandchildren, an ancestor per parent with probability $1/2$, and, with probability $1/2$, 1--3
substitutes per parent with correlation between $0.7$ and $0.95$. Noise covariates come in blocks
(loadings between $0.3$ and $0.8$) or AR(1) chains (coefficient between $0.4$ and $0.8$), the signal
accounts for 45\% to 75\% of the variance of $Y$, and each function is monotone with probability
$0.6$. The draw produced 39 networks with children and spouses, 5 with children but no spouses and 16
with parents only (51 with substitutes), and the mean blanket size was $5.8$.

\subsection{Results}

Table~\ref{tab:summary} summarises the five validations. The vote improved on DVR-NP in the four
designs in which most or all blankets contain descendants of $Y$, and did not differ significantly
from it in the parents-only design. The comparison with vinereg-py points in the same direction.

\begin{table}[t]
\centering\small
\caption{Validation studies: mean $F_1$ of the vote and of the two D-vine regression baselines.
Designs A--C have $n=300$ and $p=20$; D and E have $n=100$ and $p=150$. Units: replicates or
networks (replicate--scenario pairs in A). W/T/L: units won, tied and lost by the vote against
DVR-NP. All $p$-values are from two-sided
Wilcoxon signed-rank tests on paired $F_1$ scores; a dash means the quantity was not computed.}
\label{tab:summary}
\setlength{\tabcolsep}{3.2pt}\footnotesize
\begin{tabular}{@{}lcccccccccc@{}}
\toprule
& & & & \multicolumn{4}{c}{Vote $-$ DVR-NP} & & \multicolumn{2}{c}{Vote $-$ vinereg-py}\\
\cmidrule(lr){5-8}\cmidrule(lr){10-11}
Design & Units & Vote & DVR-NP & Diff. & 95\% CI & W/T/L & $p$ & vinereg-py & Diff. & $p$\\
\midrule
A, $c=0.35$ & 150 & 0.921 & 0.939 & $-0.018$ & -- & -- & 0.072 & 0.942 & $-0.021$ & 0.099\\
A, $c=0.25$$^a$ & 150 & -- & 0.939 & $-0.025$ & -- & -- & 0.054 & -- & -- & --\\
B & 60 & 0.905 & 0.835 & $+0.071$ & -- & 41/13/6 & $1.4\times10^{-5}$ & 0.807 & $+0.099$ & $4\times10^{-8}$\\
C & 100 & 0.837 & 0.777 & $+0.060$ & $[0.028, 0.094]$ & 42/41/17 & $3.6\times10^{-4}$ & 0.741 & $+0.097$ & $1.8\times10^{-6}$\\
D & 40 & 0.719 & 0.572 & $+0.147$ & $[0.100, 0.192]$ & 32/4/4 & $1.4\times10^{-5}$ & 0.471 & $+0.248$ & $1.3\times10^{-7}$\\
E & 60 & 0.590 & 0.484 & $+0.106$ & $[0.063, 0.151]$ & 40/11/9 & $8.3\times10^{-5}$ & 0.453 & $+0.137$ & $2.2\times10^{-5}$\\
\bottomrule
\end{tabular}

\smallskip
\begin{minipage}{\linewidth}\footnotesize
$^a$The validation data of design A had already been used to validate $c=0.35$; $c=0.25$ was chosen
on the exploration data of design B, so this row is a re-analysis rather than a validation with a
rule fixed in advance.
Bootstrap 95\% confidence intervals for the differences with vinereg-py: B $[0.074, 0.124]$; C
$[0.061, 0.132]$; D $[0.198, 0.296]$; E $[0.082, 0.191]$; A ($c=0.35$) $[-0.043, -0.000]$.
\end{minipage}
\end{table}

\paragraph{Parents only (design A).} On the validation data (150 replicate--scenario pairs), the vote
with $c=0.35$ did not differ significantly from DVR-NP ($0.921$ against $0.939$). Dißmann + pruning
alone had $F_1$ $0.894$.
The vote with $c=0.35$ beat each of the eight Markov blanket algorithm--test combinations
(Holm-adjusted $p\le0.007$): by about $0.04$ against IAMB and Grow--Shrink with the NP test ($F_1$ $0.879$ and
$0.880$), and by $0.28$ to $0.32$ against the Fisher-$z$ versions ($0.603$ to $0.638$). The
Fisher-$z$ versions were competitive with monotone signal and collapsed with non-monotone signal
($F_1$ between $0$ and $0.18$). By scenario, the vote did best relative to DVR-NP when the three
parents were in the same block: in the concentrated scenario the vote with $c=0.35$ reached $0.893$
against $0.811$ for DVR-NP. The voting rules we evaluated on these data, including variants that
combine a parametric and the nonparametric engine and are not used elsewhere in this paper, ranged
from $0.893$ to $0.906$ ($p\approx0.001$ against DVR-NP).
In that scenario, however, PC-simple and HITON-PC with Fisher's $z$ were better still ($0.952$ and
$0.938$ against $0.893$ for the vote with $c=0.35$; $p=0.016$ and $0.039$). With non-monotone signal
DVR-NP was the best method ($F_1$ $0.99$ to $1.00$).

Table~\ref{tab:thresholdA} shows the effect of the threshold on the exploration data of design A.
High thresholds remove false positives but also true variables. With the nonparametric engine and
$n=300$, the true variables were selected on average by $14.65$ of the 20 structures, and only 59\%
of them reached 15 of 20.

\begin{table}[t]
\centering\small
\caption{Design A, exploration data (150 pairs): effect of the threshold. TP: true positives (out of 3);
FP: false positives.}\label{tab:thresholdA}
\begin{tabular}{@{}lcccc@{}}
\toprule
Rule & $F_1$ & TP & FP & Exact \\
\midrule
Vote, $c=0.20$ & 0.884 & 2.85 & 0.66 & 46\%\\
Vote, $c=0.25$ & 0.909 & 2.81 & 0.41 & 57\%\\
Vote, $c=0.30$ & 0.911 & 2.73 & 0.27 & 58\%\\
Vote, $c=0.35$ & 0.911 & 2.65 & 0.14 & 58\%\\
Vote, $c=0.50$ & 0.865 & 2.39 & 0.04 & 45\%\\
Vote, $c=0.75$ & 0.715 & 1.77 & 0.00 & 12\%\\
Vote, $c=0.90$ & 0.563 & 1.34 & 0.00 & 7\%\\
Dißmann + pruning & 0.846 & 2.45 & 0.29 & 43\%\\
DVR-NP & 0.940 & 2.75 & 0.07 & 73\%\\
\bottomrule
\end{tabular}
\end{table}

\paragraph{Children and spouses (design B).} Table~\ref{tab:B} lists the validation results. The vote
improved on DVR-NP with both signals: $0.916$ against $0.826$ with monotone signal (23/6/1,
$p=0.00018$) and $0.895$ against $0.843$ with non-monotone signal (18/7/5, $p=0.021$). With Holm's
correction, it also beat IAMB with the NP test, IAMB and Grow--Shrink with Fisher's $z$, Dißmann +
pruning alone and the vote with $c=0.35$. The difference with Grow--Shrink with the NP test was not
significant ($+0.027$, $p=0.13$). In the exploration data, DVR-NP selected on average $0.96$ of the
three parents with monotone signal. Once the children are in the model, the additional likelihood
contributed by the parents does not pay the AIC penalty, whereas the vote decides each variable
through its own edge with $Y$. Also in the exploration data, PC-simple and HITON-PC found none of the
spouses, as expected from algorithms that target the parent--child set.

\begin{table}[t]
\centering\small
\caption{Design B, validation (60 pairs): mean $F_1$.}\label{tab:B}
\begin{tabular}{@{}lc@{\qquad}lc@{}}
\toprule
Method & $F_1$ & Method & $F_1$\\
\midrule
Vote, $c=0.25$ & \textbf{0.905} & IAMB (NP) & 0.856\\
Grow--Shrink (NP) & 0.879 & DVR-NP & 0.835\\
Dißmann + pruning & 0.865 & vinereg-py & 0.807\\
Vote, $c=0.35$ & 0.859 & Grow--Shrink (Fz) & 0.536\\
 & & IAMB (Fz) & 0.516\\
\bottomrule
\end{tabular}
\end{table}

\paragraph{Random networks (design C).} Table~\ref{tab:C} reports the overall results and the
recovery of each type of blanket variable. The advantage of the vote comes from the networks with
children and spouses ($0.791$ against $0.663$, 41/16/5, $p=4.4\times10^{-8}$). In networks with
children but no spouses the difference was not significant ($0.901$ against $0.908$, $p=0.62$). In
networks with parents only, DVR-NP was better ($0.987$ against $0.918$, 0/18/8, $p=0.0078$) and had
fewer false positives. When at least one edge of $Y$ was non-monotone (81 networks), the vote was
better ($0.830$ against $0.760$, $p=0.00026$). When all were monotone (19 networks), the difference
was not significant ($0.868$ against $0.848$, $p=0.57$). Spouses were hard for both methods. As secondary comparisons,
Dißmann + pruning ($+0.052$, $p=0.0013$) and the vote with $c=0.35$ ($+0.048$, $p=0.0025$) were also
better than DVR-NP.

\begin{table}[t]
\centering\small
\caption{Design C, 100 random networks. Left: overall results. Right: percentage of the parents,
children and spouses of $Y$ that were selected.}\label{tab:C}
\begin{tabular}{@{}lccccc@{\qquad}ccc@{}}
\toprule
Method & $F_1$ & Recall & Precision & FP & Exact & Parents & Children & Spouses\\
\midrule
Vote, $c=0.25$ & \textbf{0.837} & 0.784 & 0.948 & 0.22 & 0.29 & 96.7 & 79.9 & 18.1\\
Dißmann + pruning & 0.829 & 0.762 & 0.972 & 0.12 & 0.34 & -- & -- & --\\
Vote, $c=0.35$ & 0.825 & 0.752 & 0.973 & 0.10 & 0.31 & -- & -- & --\\
DVR-NP & 0.777 & 0.682 & 0.994 & 0.03 & 0.33 & 84.0 & 63.8 & 9.0\\
\bottomrule
\end{tabular}
\end{table}

\paragraph{High dimension (designs D and E).} Table~\ref{tab:HD} reports both designs. In design D the
vote improved on DVR-NP with monotone signal ($0.770$ against $0.593$, 17/3/0, $p=0.00029$) and with
non-monotone signal ($0.667$ against $0.551$, 15/1/4, $p=0.012$). With monotone signal it found on
average $4.55$ of the seven blanket variables, against $3.25$ for DVR-NP: $0.90$ against $0.45$ of the
three parents, $1.95$ against $1.60$ of the two children and $1.70$ against $1.20$ of the two
spouses. It selected $0.10$ variables outside the blanket, against $0.65$. Dißmann + pruning alone
had almost the same mean $F_1$ as DVR-NP ($0.575$ against $0.572$), so in high dimension the gain
comes from voting. Raising the threshold lowered the
$F_1$ to $0.636$ ($c=0.35$) and $0.512$ ($c=0.50$), as Theorem~\ref{thm:vote} leads one to expect when
spouses are reached by fewer than half of the structures. In design E the vote improved on DVR-NP in
the 44 networks with descendants ($0.582$ against $0.453$, 32/6/6, $p=8.2\times10^{-5}$). In the 16
networks with parents only, the difference was not significant ($0.610$ against $0.569$, 8/5/3,
$p=0.31$). It selected $0.43$
variables outside the blanket per network, against $0.95$ for DVR-NP. The absolute $F_1$ values are
low for every method in design E.

\begin{table}[t]
\centering\small
\caption{High-dimensional designs ($n=100$, $p=150$): mean $F_1$ (and recall, precision and false
positives per network for design E).}\label{tab:HD}
\begin{tabular}{@{}lcccc@{\qquad}cccc@{}}
\toprule
& \multicolumn{3}{c}{D (40 replicates)} & & \multicolumn{4}{c}{E (60 networks)}\\
\cmidrule(lr){2-4}\cmidrule(lr){6-9}
Method & Monotone & Non-mon. & All & & $F_1$ & Recall & Precision & FP\\
\midrule
Vote, $c=0.25$ & \textbf{0.770} & \textbf{0.667} & \textbf{0.719} & & \textbf{0.590} & 0.488 & 0.858 & 0.43\\
Vote, $c=0.35$ & 0.729 & 0.543 & 0.636 & & 0.565 & 0.445 & 0.906 & 0.23\\
Dißmann + pruning & 0.701 & 0.449 & 0.575 & & 0.517 & 0.410 & 0.834 & 0.43\\
DVR-NP & 0.593 & 0.551 & 0.572 & & 0.484 & 0.406 & 0.746 & 0.95\\
Vote, $c=0.50$ & 0.653 & 0.371 & 0.512 & & -- & -- & -- & --\\
\bottomrule
\end{tabular}
\end{table}

\section{Discussion and limitations}\label{sec:discussion}

Under faithfulness to a DAG, every regular vine contains the parents and children of $Y$ among its
neighbours, and reaches a spouse only when the conditioning set of its edge leaves an active path to
$Y$, for instance by containing a common child (Theorem~\ref{thm:dsep} and Corollary~\ref{cor:pc}).
Pruning removes the other variables from a structure whenever its neighbours contain the blanket
(Theorem~\ref{thm:pruning} and Lemma~\ref{lem:output}), and voting recovers the spouses if the
threshold is low enough (Theorem~\ref{thm:vote}). In the simulations, the gains over D-vine
regression appeared in the designs whose blankets contain descendants of $Y$, and the population
computation of Section~\ref{sec:vote:illus} explains why thresholds of $0.5$ fail there. Several
limitations qualify these conclusions.

\paragraph{Assumptions behind the theory.} The population results use Lemma~\ref{lem:pi}, which
requires the simplifying assumption for every vine involved. Distributions with a Gaussian copula
satisfy it, but the nonlinear data-generating processes of our simulations in general do not.
Without it, spurious independence can appear from the second tree on and spurious dependence from
the third \citep{bergsma2011,spanhel2019}. The theory is exact when the assumption holds and should
otherwise be read as a guide. Pruning itself (Theorem~\ref{thm:pruning}) does not need the
assumption, but our pruning test, which uses the last edge of a D-vine, does. The large-sample
results also rely on Assumption~\ref{ass:tests}, which a fixed level $\alpha=0.05$ does not satisfy,
and the null distribution of Lemma~\ref{lem:null} is exact only in the first tree of structures
chosen independently of the data. The high-dimensional version uses data-dependent and truncated
structures, so Theorem~\ref{thm:finite} does not apply to it, and Theorem~\ref{thm:vote} is a
fixed-dimension result.

\paragraph{Comparisons.} DVR-NP is our implementation of D-vine regression with our kernel engine,
and vinereg-py is a translation of the R package \texttt{vinereg}, not the package itself. On eight
fixed data sets the official package (nonparametric pair copulas, AIC) differed from the translation
in all eight and selected more variables, with mean $F_1$ $0.707$ against $0.878$ for the
translation. The translation uses rank-based margins instead of kernel density estimates, a
simplified normalisation of the pair-copula estimate, and no weights or discrete variables. The
Markov blanket algorithms were also implemented by us. A full comparison with the official
\texttt{vinereg} and \texttt{bnlearn} implementations is in preparation. When the blanket consists
only of parents, the difference between D-vine regression and the vote was not significant in
design A, and D-vine regression was better in the parents-only networks of design C. Its forward
search suits this case, and the vote pays for its extra structures with extra false positives. The
vote is also slower: more than 30 times slower than D-vine regression with $p=20$, and 35 to 40
times slower with $p=150$.

\paragraph{Threshold and structures.} Both thresholds were chosen on exploration data and then
validated with new seeds. By Theorem~\ref{thm:vote}, the right threshold depends on how often the
structures reach the spouses, which is unknown in practice, and Example~\ref{ex:nothreshold} shows
that for some collections of structures no threshold works. A final pruning of the voted set avoids
this problem in the population (Section~\ref{sec:vote}), but we have not evaluated it. Estimating the
inclusion probabilities by subsampling, or looking for a gap in the sorted frequencies, are natural
candidates for a data-driven rule. The mixture of one Dißmann structure, 15 random R-vines and 4
random D-vines was fixed before the simulations and not compared with other mixtures, other numbers
of structures, or pruning of the union of the candidate sets of all structures. In the population,
the last option also returns $\MB(Y)$ whenever every spouse is reached by at least one structure
(Theorem~\ref{thm:pruning}). Spouses remain hard to recover: in the random networks of design C the
vote found $18\%$ of them, twice the rate of DVR-NP but still low. A missing spouse can also let one
of its parents survive pruning (Lemma~\ref{lem:output}).

\paragraph{Scope of the evidence.} All evidence comes from simulation designs that we constructed,
with $n$ between 100 and 300 and $p$ between 20 and 150. In high dimension only one combination of
$n$ and $p$ was studied, and the absolute $F_1$ values in design E are low for all methods. The rule
``prefix of a D-vine with $Y$ at one end, then pruning'' (Corollary~\ref{cor:prefix}), which needs no
faithfulness, has not been evaluated on data.

\section{Conclusion}\label{sec:conclusion}

Reading a regular vine as a collection of conditional independence statements about $Y$, one per
covariate, describes what a single vine can and cannot see. It always sees the parents and children
of $Y$, and it sees a spouse only through a conditioning set that leaves a path to $Y$ open. Pruning
each structure and voting over many structures turns this description into a selection procedure.
Under consistent tests its limit can be characterised and its threshold has a clear meaning,
although a suitable threshold need not exist. In our simulations the procedure was most useful when
the Markov blanket contains descendants of the response, a common situation in Bayesian networks and
the one in which greedy forward selection tends to lose parents.

\section*{Acknowledgements}
The authors used Claude (Anthropic) for drafting and editing parts of the text, checking proofs
numerically and verifying references, and ChatGPT (OpenAI) for literature review, bibliographic
checks and language editing. All content was reviewed by the authors, who take full responsibility
for it.

\appendix

\section{Technical remarks on the implementation}\label{app:tech}

\subsection{The two kernel estimates}\label{app:kernel}

The ratio $\hat c$ of Section~\ref{sec:method} estimates the copula density, but it is not itself a
copula density in finite samples. It need not integrate to one or have uniform margins. For
example, with $n=10$, inputs $(i/11,i/11)$ for $i=1,\dots,10$ and no observation left out,
$\int_0^1\hat c(0.5,v)\,dv\approx1.019$ and $\int_0^1\!\int_0^1\hat c(u,v)\,du\,dv\approx1.001$.

The $h$-function estimate $\hat h(u\mid v)$ is the conditional distribution function of $S$ given $T$
under the kernel estimate $\hat f$, evaluated at $s=\Phi^{-1}(u)$. Its derivative in $u$ is
$\hat f(s,t)/\{\varphi(s)\hat f_T(t)\}$, which differs from $\hat c(u,v)$ because the denominator uses
$\varphi(s)$ instead of $\hat f_S(s)$. The two are therefore separate kernel estimates, of the
conditional distribution function and of the copula density, and not the $h$-function and the
density of a single fitted copula. In our procedure $\hat c$ enters only through $\hat I$ and the
edge log-likelihood of DVR-NP, and $\hat h$ only through the transformed inputs of later trees.

\subsection{Exactness of the Monte Carlo test}\label{app:null}

In the first tree, under independence, the Monte Carlo $p$-value satisfies $P(p\le\alpha)\le\alpha$
when the probability is taken over both the data and the null draws. With the null draws held fixed,
as in our implementation, this holds only approximately. In trees after the first, the inputs are
estimated $h$-function values rather than independent samples, so the null of Lemma~\ref{lem:null}
is an approximation there. The lemma also assumes that the pair is fixed in advance. This holds in
the first tree of the random R-vines and D-vines. It does not hold for Dißmann's structure, whose
edges are chosen because their $\hat I$ is large, and conditionally on that choice the nominal level
is not attained.

\subsection{A single neighbour is not pruned}\label{app:single}

Algorithm~\ref{alg:vote} keeps a single neighbour without a pruning test. Under the assumptions of
Theorem~\ref{thm:dsep} this makes no difference in the population. If $\nb_\V(Y)=\{j\}$, then
$\PC(Y)\subseteq\{j\}$ by Corollary~\ref{cor:pc}(a). If $\PC(Y)$ were empty, then $\SP(Y)$ would be
empty as well, so $\MB(Y)=\emptyset$, $Y$ would have no edges in $G$, and $\nb_\V(Y)$ would be empty.
Hence $j\in\PC(Y)$, and pruning never removes elements of $\PC(Y)$.

\subsection{Reach rates of the individual spouses}\label{app:spouses}

In the population computation of Section~\ref{sec:vote:illus}, $X_{15}$ is reached when its edge
with $Y$ is conditioned on its child $X_{17}$ or on the grandchild $X_{19}$, and $X_{16}$ only
through $X_{18}$. For a uniformly random D-vine with $Y$ at one end, $X_{15}$ is a neighbour when it
is not the first of $\{X_{15},X_{17},X_{19}\}$ in the order, and $X_{16}$ when $X_{18}$ precedes it,
so the rates are $2/3$ and $1/2$. With $Y$ in a uniformly random position the rates are $1/2$ and
$1/3$. In a separate run of 2000 random R-vines (seed 9) the observed rates were $0.490$ and
$0.335$.


\begin{thebibliography}{99}
\providecommand{\natexlab}[1]{#1}

\bibitem[{Aas et~al.(2009)}]{aas2009}
Aas, K., Czado, C., Frigessi, A. and Bakken, H. (2009).
\newblock Pair-copula constructions of multiple dependence.
\newblock \emph{Insurance: Mathematics and Economics}, 44(2):182--198.

\bibitem[{Averin et~al.(2026)}]{averin2026}
Averin, P., Moysiadis, T. and Katakis, I. (2026).
\newblock Conditional independence tests for constraint-based causal discovery:
  A survey.
\newblock \emph{Transactions on Machine Learning Research}.
  arXiv:2608.11156.

\bibitem[{Aliferis et~al.(2010)}]{aliferis2010}
Aliferis, C.~F., Statnikov, A., Tsamardinos, I., Mani, S. and Koutsoukos, X.~D. (2010).
\newblock Local causal and {M}arkov blanket induction for causal discovery and feature selection
  for classification. {P}art {I}: Algorithms and empirical evaluation.
\newblock \emph{Journal of Machine Learning Research}, 11:171--234.

\bibitem[{Bauer and Czado(2016)}]{bauer2016}
Bauer, A. and Czado, C. (2016).
\newblock Pair-copula {B}ayesian networks.
\newblock \emph{Journal of Computational and Graphical Statistics}, 25(4):1248--1271.

\bibitem[{Bedford and Cooke(2001)}]{bedford2001}
Bedford, T. and Cooke, R.~M. (2001).
\newblock Probability density decomposition for conditionally dependent random variables modeled
  by vines.
\newblock \emph{Annals of Mathematics and Artificial Intelligence}, 32:245--268.

\bibitem[{Bedford and Cooke(2002)}]{bedford2002}
Bedford, T. and Cooke, R.~M. (2002).
\newblock Vines---a new graphical model for dependent random variables.
\newblock \emph{The Annals of Statistics}, 30(4):1031--1068.



\bibitem[{Bergsma(2011)}]{bergsma2011}
Bergsma, W.~P. (2011).
\newblock Nonparametric testing of conditional independence by means of the partial copula.
\newblock arXiv:1101.4607.

\bibitem[{Bianchi et~al.(2023)}]{bianchi2023}
Bianchi, P., Elgui, K. and Portier, F. (2023).
\newblock Conditional independence testing via weighted partial copulas.
\newblock \emph{Journal of Multivariate Analysis}, 193:105120.

\bibitem[{Bortolato and Roma(2026)}]{bortolato2026}
Bortolato, E. and Roma, E. (2026).
\newblock Copula e-values for conditional independence, with error control on the causal skeleton.
\newblock arXiv:2612.10837.

\bibitem[{B{\"u}hlmann et~al.(2010)}]{buhlmann2010}
B{\"u}hlmann, P., Kalisch, M. and Maathuis, M.~H. (2010).
\newblock Variable selection in high-dimensional linear models: partially faithful distributions
  and the {PC}-simple algorithm.
\newblock \emph{Biometrika}, 97(2):261--278.

\bibitem[{Chen et~al.(2026)}]{chen2026csmb}
Chen, Z., Yang, Y., Li, C., Yang, J., Li, M., Chen, Z., Wang, M.
  and Gui, X. (2026).
\newblock A constrain--select Markov blanket discovery algorithm for
  causal feature selection.
\newblock \emph{Neurocomputing}, 683:133517.

\bibitem[{Chow and Liu(1968)}]{chowliu1968}
Chow, C.~K. and Liu, C.~N. (1968).
\newblock Approximating discrete probability distributions with dependence trees.
\newblock \emph{IEEE Transactions on Information Theory}, 14(3):462--467.

\bibitem[{Colombo and Maathuis(2014)}]{colombo2014}
Colombo, D. and Maathuis, M.~H. (2014).
\newblock Order-independent constraint-based causal structure learning.
\newblock \emph{Journal of Machine Learning Research}, 15(116):3921--3962.

\bibitem[{Czado(2019)}]{czado2019}
Czado, C. (2019).
\newblock \emph{Analyzing Dependent Data with Vine Copulas:
  A Practical Guide With R}.
\newblock Lecture Notes in Statistics, vol. 222. Springer, Cham.

\bibitem[{Di{\ss}mann et~al.(2013)}]{dissmann2013}
Di{\ss}mann, J., Brechmann, E.~C., Czado, C. and Kurowicka, D. (2013).
\newblock Selecting and estimating regular vine copulae and application to financial returns.
\newblock \emph{Computational Statistics \& Data Analysis}, 59:52--69.

\bibitem[{Geenens et~al.(2017)}]{geenens2017}
Geenens, G., Charpentier, A. and Paindaveine, D. (2017).
\newblock Probit transformation for nonparametric kernel estimation of the copula density.
\newblock \emph{Bernoulli}, 23(3):1848--1873.

\bibitem[{Hassan et~al.(2025)}]{hassan2025}
Hassan, A., Paik, J.~H., Khare, S.~R. and Hassan, S.~A. (2025).
\newblock A wrapper feature selection approach using {M}arkov blankets.
\newblock \emph{Pattern Recognition}, 158:111069.

\bibitem[{Holmsen et~al.(2026)}]{holmsen2026}
Holmsen, S., {\O}ksnes, B.~O., Hob{\ae}k Haff, I., Richardson, S.
  and Ramezani-Kebrya, A. (2026).
\newblock Non-parametric mutual information estimation with vine copulas.
\newblock arXiv:2611.07693. Accepted at NeurIPS 2026.

\bibitem[{Joe(1989)}]{joe1989}
Joe, H. (1989).
\newblock Estimation of entropy and other functionals of a multivariate density.
\newblock \emph{Annals of the Institute of Statistical Mathematics}, 41(4):683--697.



\bibitem[{Kraus and Czado(2017)}]{kraus2017}
Kraus, D. and Czado, C. (2017).
\newblock D-vine copula based quantile regression.
\newblock \emph{Computational Statistics \& Data Analysis}, 110:1--18.

\bibitem[{Kurowicka and Cooke(2006)}]{kurowicka2006}
Kurowicka, D. and Cooke, R.~M. (2006).
\newblock \emph{Uncertainty Analysis with High Dimensional Dependence Modelling}.
\newblock Wiley, Chichester.

\bibitem[{Kurz(2022)}]{kurz2022}
Kurz, M.~S. (2022).
\newblock Vine copula based knockoff generation for high-dimensional controlled variable selection.
\newblock arXiv:2210.11196.

\bibitem[{Lauritzen(1996)}]{lauritzen1996}
Lauritzen, S.~L. (1996).
\newblock \emph{Graphical Models}.
\newblock Oxford University Press, Oxford.

\bibitem[{Lee et~al.(2026)}]{lee2026}
Lee, L.~K., Krishnamoorthy, R. and Piatkowski, N. (2026).
\newblock High-order Markov blanket discovery via a $k$-order
  relaxation of the faithfulness assumption.
\newblock In \emph{Proceedings of the 42nd Conference on
  Uncertainty in Artificial Intelligence}, Proceedings of
  Machine Learning Research, 337:3338--3354.

\bibitem[{Margaritis and Thrun(1999)}]{margaritis1999}
Margaritis, D. and Thrun, S. (1999).
\newblock Bayesian network induction via local neighborhoods.
\newblock In \emph{Advances in Neural Information Processing Systems 12}, pages 505--511. MIT Press.

\bibitem[{M{\'a}rquez Urbina et~al.(2026)}]{marquezurbina2026}
M{\'a}rquez Urbina, J.~U., Rom{\'a}n V{\'a}squez, A., Gonz{\'a}lez Far{\'i}as, G. and Escarela, G. (2026).
\newblock Vine copula knockoffs for variable selection in gene expression studies.
\newblock \emph{Canadian Journal of Statistics}, e70065.

\bibitem[{Meinshausen and B{\"u}hlmann(2010)}]{meinshausen2010}
Meinshausen, N. and B{\"u}hlmann, P. (2010).
\newblock Stability selection.
\newblock \emph{Journal of the Royal Statistical Society, Series B}, 72(4):417--473.

\bibitem[{Morales-N{\'a}poles(2011)}]{moralesnapoles2011}
Morales-N{\'a}poles, O. (2011).
\newblock Counting vines.
\newblock In D. Kurowicka and H. Joe, editors,
  \emph{Dependence Modeling: Vine Copula Handbook},
  chapter 9, pages 189--218. World Scientific, Singapore.

\bibitem[{Musella et~al.(2019)}]{musella2019}
Musella, F., Vicard, P. and Vitale, V. (2019).
\newblock Copula {G}row--{S}hrink algorithm for structural learning.
\newblock In \emph{Statistical Learning of Complex Data}, Studies in Classification, Data Analysis,
  and Knowledge Organization, pages 163--171. Springer, Cham.

\bibitem[{Nagler and Czado(2016)}]{nagler2016}
Nagler, T. and Czado, C. (2016).
\newblock Evading the curse of dimensionality in nonparametric density estimation with simplified
  vine copulas.
\newblock \emph{Journal of Multivariate Analysis}, 151:69--89.

\bibitem[{Nagler et~al.(2017)}]{nagler2017}
Nagler, T., Schellhase, C. and Czado, C. (2017).
\newblock Nonparametric estimation of simplified vine copula models: comparison of methods.
\newblock \emph{Dependence Modeling}, 5(1):99--120.

\bibitem[{Pearl(1988)}]{pearl1988}
Pearl, J. (1988).
\newblock \emph{Probabilistic Reasoning in Intelligent Systems: Networks of Plausible Inference}.
\newblock Morgan Kaufmann, San Mateo, CA.

\bibitem[{Petersen and Hansen(2021)}]{petersen2021}
Petersen, L. and Hansen, N.~R. (2021).
\newblock Testing conditional independence via quantile regression based partial copulas.
\newblock \emph{Journal of Machine Learning Research}, 22(70):1--47.

\bibitem[{Rom{\'a}n V{\'a}squez et~al.(2025)}]{romanvasquez2025}
Rom{\'a}n V{\'a}squez, A., M{\'a}rquez Urbina, J.~U., Gonz{\'a}lez Far{\'i}as, G. and Escarela, G. (2025).
\newblock Derandomized truncated {D}-vine copula knockoffs with e-values to control the false
  discovery rate.
\newblock \emph{Computational Statistics}, 40(7):3843--3866.

\bibitem[{{\c{S}}ahin and Czado(2024)}]{sahin2024}
{\c{S}}ahin, {\"O}. and Czado, C. (2024).
\newblock High-dimensional sparse vine copula regression with application to genomic prediction.
\newblock \emph{Biometrics}, 80(1):ujad042.

\bibitem[{{\c{S}}ahin and Joe(2025)}]{sahinjoe2025}
{\c{S}}ahin, {\"O}. and Joe, H. (2025).
\newblock Vine copula-based classifiers with applications.
\newblock \emph{Journal of Classification}, 42(2):335--363.

\bibitem[{Samad et~al.(2026)}]{samad2026}
Samad, M.~D., Hou, Y., Witherow, M.~A. and Diawara, N. (2026).
\newblock Vine copulas for analyzing multivariate conditional dependencies
  in electronic health records data.
\newblock In \emph{2026 IEEE 14th International Conference on Healthcare
  Informatics (ICHI)}. IEEE.
\newblock doi:10.1109/ICHI69079.2026.00065.
\newblock arXiv:2604.07706.

\bibitem[{Spanhel and Kurz(2019)}]{spanhel2019}
Spanhel, F. and Kurz, M.~S. (2019).
\newblock Simplified vine copula models: approximations based on the simplifying assumption.
\newblock \emph{Electronic Journal of Statistics}, 13(1):1254--1291.

\bibitem[{Pfeifer and Kov{\'a}cs(2026)}]{pfeifer2026}
Pfeifer, D. and Kov{\'a}cs, E.~A. (2026).
\newblock Trunc-Opt vine building algorithms.
\newblock \emph{Information Sciences}, 755:123759.

\bibitem[{Spirtes et~al.(2000)}]{spirtes2000}
Spirtes, P., Glymour, C. and Scheines, R. (2000).
\newblock \emph{Causation, Prediction, and Search}.
\newblock 2nd edition. MIT Press, Cambridge, MA.

\bibitem[{Tepegjozova et~al.(2022)}]{tepegjozova2022}
Tepegjozova, M., Zhou, J., Claeskens, G. and Czado, C. (2022).
\newblock Nonparametric {C}- and {D}-vine-based quantile regression.
\newblock \emph{Dependence Modeling}, 10(1):1--21.

\bibitem[{Tsamardinos et~al.(2003)}]{tsamardinos2003}
Tsamardinos, I., Aliferis, C.~F. and Statnikov, A. (2003).
\newblock Algorithms for large scale {M}arkov blanket discovery.
\newblock In \emph{Proceedings of the Sixteenth International Florida Artificial Intelligence
  Research Society Conference (FLAIRS)}, pages 376--381.

\bibitem[{Vatter and Nagler(2025)}]{vatter2025}
Vatter, T. and Nagler, T. (2025).
\newblock Throwing vines at the wall: structure learning via random search.
\newblock arXiv:2510.20035.

\end{thebibliography}
\end{document}